\documentclass[aps,prl,twocolumn,superscriptaddress,floatfix,longbibliography]{revtex4-2}
\usepackage{amsmath,amssymb,graphicx}
\usepackage[colorlinks=true,linkcolor=blue,citecolor=blue,urlcolor=blue]{hyperref}

\hypersetup{pdftitle={Conjecture-free quantum energy advantage in comparing distant data},pdfauthor={Chon-Fai Kam}}
\begin{document}

\title{Conjecture-free quantum energy advantage in comparing distant data}

\author{Chon-Fai Kam}
\email{dubussygauss@gmail.com}
\affiliation{Dipartimento di Fisica e Chimica ``Emilio Segr\`e'', Universit\`a degli Studi di Palermo, Via Archirafi 36, I-90123 Palermo, Italy}
\affiliation{DSIMB, Inserm, BIGR U1134, Universit\'e Paris Cit\'e \& Universit\'e de La R\'eunion, 75015 Paris, France}

\begin{abstract}
Two $n$-bit strings have been compared with less communication than any classical protocol allows. We prove that on an optical link of transmissivity $\eta$ at temperature $T$ this also takes less signal energy. Protocols with classical messages and private coins pay at least $(1-\eta)\eta^{-1}kT\ln2$ for each of the order $\sqrt n$ bits they must leak, at any frequency. A quantum protocol with joint detection needs $O(\eta^{-1}kT\log n)$, since a carrier at $\hbar\omega\approx kT\ln n$ keeps its few photons free of thermal noise. This energy advantage grows with $n$ for an explicit task and holds without conjectures or oracles.
\end{abstract}

\maketitle

An energy advantage of a quantum device~\cite{Auffeves2022,FellousAsiani2023,Jaschke2023,Ramos2026} must survive better classical algorithms. The one claimed for photonic boson sampling~\cite{Aaronson2013,Soret2026} is measured against an exact sampler~\cite{CC2018}, and polynomial-time approximate samplers of typical lossy devices have been reported since~\cite{GoJeong2026,Lim2026,Angrisani2026}. We prove an energy advantage that better classical algorithms cannot remove. Two distant parties each hold $n$ bits and send light to a referee, who decides whether the strings are equal. On a lossy link at temperature $T$, classical messages with private coins cost signal energy of order $\sqrt n\,kT$ or more, whereas a quantum protocol needs $O(kT\log n)$ when thermal photons are the only noise.

In this simultaneous-message setting, quantum fingerprints of $O(\log n)$ qubits suffice~\cite{Buhrman2001}, whereas classical messages with private coins need $\Theta(\sqrt n)$ bits~\cite{Newman1996,Babai1997,Ambainis1996}. Such separations in communication hold unconditionally~\cite{Raz1999,Gavinsky2008,Buhrman2010,Kretschmer2025}, while the energy advantage known for Simon's problem is relative to an oracle~\cite{Meier2025}. Arrazola and L\"utkenhaus showed that coherent states and linear optics implement the quantum protocol with a mean photon number independent of $n$~\cite{Arrazola2014,Arrazola2014b}, and argued that on an ideal link this reduces the energy by an unbounded factor~\cite{Arrazola2014}. Experiments on this and a related problem have transmitted less information than the best known classical protocol~\cite{Xu2015,Zhong2021,Kumar2019} and, in one case, less than any classical protocol could~\cite{Guan2016}.

Fewer photons do not by themselves mean less energy, because a quantum protocol spreads its photons over $\Theta(n)$ modes and collects noise in every one of them. At fixed noise per mode its photon number therefore grows as $\sqrt n$ again, which leaves a constant-factor gain~\cite{Lipka2020}. On the classical side, a sender can trade photons for modes, as in pulse-position modulation~\cite{Pierce1978}. The proven lower bound on the photon count of classical protocols then falls as the inverse logarithm of the mode count~\cite{Marwah2020}.

We show that both obstacles disappear on a lossy link at temperature $T$ when the cost is counted in joules, because the thermal occupation of the link governs both sides of the comparison. At low frequency photons are cheap but carry little information~\cite{Verdu1990,Ding2019,Jarzyna2017}. A classical protocol therefore pays at least $(1-\eta)\eta^{-1}kT\ln2$ for every bit of information it leaks about the inputs, whatever its encoder and frequencies, where $\eta$ is the transmissivity. Testing equality with private coins leaks order $\sqrt n$ bits. At high frequency photons are dear but the link is quiet, which suits a quantum protocol whose photon number is fixed by the error and the loss. A carrier at $\hbar\omega\simeq kT\ln n$ keeps all $\Theta(n)$ modes quiet for an energy of $O(kT\log n)$. We establish this cost for two known protocols, one with phase-locked coherent states~\cite{Arrazola2014} and one with single photons~\cite{Jachura2017}.

The main result is a two-sided bound,
\begin{subequations}\label{eq:main}
\begin{align}
E_{\rm cl}&\ \ge\ c_1\sqrt n\,\frac{1-\eta}{\eta}\,kT,\label{eq:maincl}\\
E_{\rm q}&\ \le\ c_2\ln n\,\frac{kT}{\eta},\label{eq:mainq}
\end{align}
\end{subequations}
with $c_1=0.14$ for $n\ge10^{10}$ and $c_2=16$ for $n\ge10^8$ at $\varepsilon=0.01$, as shown in the Supplemental Material (SM)~\cite{SM}. Here $E_{\rm cl}$ is the total signal energy of any protocol with classical messages and private coins, and $E_{\rm q}$ is that of the coherent-state protocol. Their ratio grows at least as $\sqrt n/\ln n$ for every $\eta<1$ and $T>0$ when thermal photons are the only noise and the usable band reaches $\hbar\omega\approx kT\ln n$. A noise floor that stays constant in frequency caps the proven ratio at a finite value. Every protocol whose parties share neither randomness nor entanglement needs at least a constant times $kT(1-\eta)/\eta$. For coherent-state codewords read by a lossless interferometer and a zero-count test, the factor $\ln n$ cannot be avoided either. A shared random string would bring the classical energy close to the quantum one, and we return to this condition below. The proof does not rely on complexity conjectures or oracles, so the gap is limited by the hardware alone.

\textit{Setting.---}We allow each sender any finite number of modes $j$ at angular frequencies $\omega_j$. Mode $j$ passes through a thermal attenuator with transmissivity $\eta_j\le\eta<1$ and an environment at temperature $T$, with independent baths for the two links. The environment adds $\nu_j=(1-\eta_j)\bar n(\omega_j)$ noise photons at the receiver, where $\bar n(\omega)=1/(e^{\hbar\omega/kT}-1)$. We take the energy of a sender to be the mean sent photon energy $\sum_j\hbar\omega_jN_j$, maximized over inputs. Cryogenic detectors, sources and classical processing dominate the energy budget of present quantum links~\cite{Yehia2024} and are excluded on both sides. The comparison is then a statement about the signal, of the same kind as the Landauer bound.

A protocol counts as classical if the referee measures each received link separately, with a measurement fixed in advance, and combines the two outcomes classically. The encoders may be squeezed or entangled across their own modes, but share no entanglement with each other or with the referee. A referee that adapts one measurement to the other outcome falls outside this class. The energy step below extends to such a referee, whereas the equality bound holds only for simultaneous messages. The quantum resource is joint detection of the two links, which also lifts the capacity of optical channels above what symbol-by-symbol detection reaches~\cite{Guha2011}. In quantum fingerprinting the referee likewise receives the quantum states themselves~\cite{Buhrman2001}. Semiclassical photodetection theory~\cite{Mandel1964} reproduces the statistics of the coherent-state protocol~\cite{Arrazola2014} but not the Hong--Ou--Mandel interference~\cite{HOM1987} of the two-photon protocol~\cite{Jachura2017}.

The coherent-state protocol needs the two carriers phase-locked, which fixes only their relative phase. The common phase reaches both links, so under the same lock the two classical outcomes can be correlated through it, as through any shared reference frame~\cite{Bartlett2007}. The reference light is public, so whoever chooses the inputs can know its phase. A protocol must therefore succeed for every value of that phase. At a fixed common phase the classical outcomes are independent given the inputs and the bound is unchanged. The dark port of the coherent-state protocol does not depend on that phase. Reference light is excluded from the energy like other stabilization. While one phase lock spans the codeword, a fixed number of reference photons per sender moves the crossover but not the scaling~\cite{SM}.

Both sides use private coins only, as do parties meeting for the first time. The same holds in open networks in which whoever chooses the inputs sees any public randomness before fixing them. A secret seed of $O(\log n)$ bits~\cite{Newman1991} would let a classical protocol test equality with a constant number of further bits~\cite{KN1997}, and the bound below would then allow an energy of order $kT$~\cite{SM}. Public randomness released after the inputs are fixed, such as a randomness beacon, acts in the same way, so the separation requires that such a source not reach both senders. Practical systems avoid shared randomness by assuming a collision-resistant hash, which brings a conjecture back in~\cite{SM}. The classical bound proved below holds whatever becomes of such assumptions.

\begin{figure*}[t]
\includegraphics[width=\textwidth]{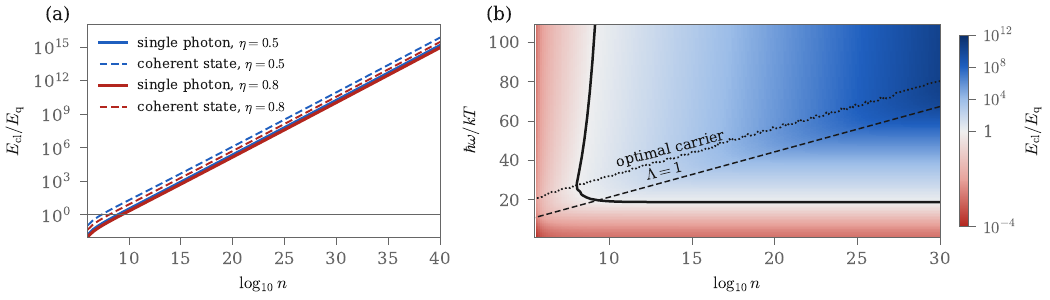}
\caption{(a) Ratio of the classical bound $E_{\rm cl}$ to the energy of the single-photon protocol (solid) and of the coherent-state protocol~\eqref{eq:quantum} (dashed), each with its optimal carrier, at total error $0.01$. (b) Ratio of $E_{\rm cl}$ to the quantum energy at $\eta=0.8$, $\varepsilon=0.01$ and fixed carrier frequency. The thick line marks equal energies, the dashed line $\Lambda=1$, and the dotted line the carrier that maximizes the ratio.}
\label{fig:regimes}
\end{figure*}

\textit{Classical bound.---}Consider any task $f(x,y)$ solved with error $\varepsilon$. Let $\mathrm{IL}(f,\varepsilon)$ be the least worst-case information that the two outcomes of a classical protocol carry about the inputs~\cite{Arrazola2016}, a form of information complexity~\cite{Chakrabarti2001,BarYossef2004,Braverman2012}. This information must pass through the two links. Given the inputs the two outcomes are independent, so the leakage is at most the information $I(X;A)$ that Alice's link carries plus the same for Bob. From the Holevo bound~\cite{Holevo1973}, the maximum-entropy property of thermal states~\cite{Weedbrook2012} and the minimum output entropy of multimode phase-covariant Gaussian channels~\cite{Giovannetti2004,Giovannetti2015,Giovannetti2014}, we obtain $I(X;A)\le\sum_j\eta_j\log_2(1+1/\nu_j)N_j$. The coefficient of $N_j$ is the capacity per photon of the thermal-loss channel~\cite{Jarzyna2017,Banaszek2020}, which measurements on individual outputs attain~\cite{Jarzyna2019}.
Information carried at frequency $\omega$ therefore costs at least
\begin{equation}
e(\omega)=\frac{\hbar\omega}{\eta\log_2\!\big(1+1/[(1-\eta)\bar n(\omega)]\big)}\ \ge\ \frac{1-\eta}{\eta}\,kT\ln2\label{eq:eomega}
\end{equation}
per bit. The function $e(\omega)$ is strictly increasing, because $x\mapsto\ln[(e^x-\eta)/(1-\eta)]$ is concave and vanishes at $x=0$. The bound~\eqref{eq:eomega} is therefore its limit as $\omega\to0$. A smaller $\eta_j$ only raises the cost. Summing over modes and links as in Sec.~I of the SM~\cite{SM}, we find
\begin{equation}
E_A+E_B\ \ge\ \mathrm{IL}(f,\varepsilon)\,\frac{1-\eta}{\eta}\,kT\ln2\label{eq:general}
\end{equation}
for every task. Low-frequency photons are cheap, but the thermal occupation $\bar n\simeq kT/\hbar\omega$ grows in step and the information per photon falls to compensate. The capacity per photon is known~\cite{Jarzyna2017}, and its wideband limit gives $kT\ln2$ per bit~\cite{Pierce1978,Caves1994}. Applied to leaked information, they turn any lower bound on information complexity into a lower bound on energy. Over a link with transmissivity $\eta$, a fraction $1-\eta$ of the sent energy ends in the bath, so the signal energy absorbed by the bath is at least $1-\eta$ times this bound. Lossless reversible transport, which escapes the minimum dissipation of logically irreversible operations~\cite{Landauer1961,Bennett1982} and any minimum dissipation per transmitted bit~\cite{Landauer1996}, is excluded by $\eta<1$.

Chakrabarti \textit{et al.}\ bounded the per-link sum $I(X;A)+I(Y;B)$ directly. For uniform inputs and private coins it grows as the simultaneous-message complexity up to logarithmic terms, for a class of functions that includes equality, where it grows as $\sqrt n$~\cite{Chakrabarti2001}. For these functions classical energy therefore grows at least as fast as classical communication complexity. Arrazola and Touchette made the constant explicit in a preprint, $\mathrm{IL}\ge F(n,\varepsilon)$~\cite{Arrazola2016}, and evaluating their bound gives $F(n,0.01)/\sqrt n\approx0.20$ for $n\ge10^{10}$. The numbers below use this constant, while for $\varepsilon<1/6$ the scaling follows from Ref.~\cite{Chakrabarti2001} alone. A coarse-graining argument~\cite{SM} gives the classical bound $E_{\rm cl}\equiv E_A+E_B\ge F(n,\varepsilon)(1-\eta)\eta^{-1}kT\ln2$. It is tight up to a constant factor, since the price per bit is attained in the wideband limit~\cite{Jarzyna2019} and the best known classical protocol~\cite{Babai1997} sends about $32\sqrt n$ bits~\cite{Guan2016}.

\textit{Coherent-state protocol.---}Alice encodes $x$ in a binary code with relative distance $\delta$ and length $m=\lceil n/R(\delta)\rceil$, where $R(\delta)=1-H_2(\delta)$ is the Gilbert--Varshamov rate~\cite{Gilbert1952}. She writes the codeword $c(x)$ into the phases of $m$ coherent pulses $|\pm\alpha\rangle$ at frequency $\omega$. Bob does the same with $c(y)$. The referee combines corresponding pulses on a balanced beam splitter and counts photons at the dark port, answering ``equal'' if and only if the count is zero. Each dark-port mode is a displaced thermal state with occupation $\nu$, displaced by zero where the codewords agree and by $\sqrt{2\eta}\,|\alpha|$ where they differ. Its vacuum probability is $(1+\nu)^{-1}e^{-|\beta|^2/(1+\nu)}$, so with $\mu=m\eta|\alpha|^2$ received photons per party a false alarm has probability at most $m\nu$ and a miss at most $e^{-2\delta\mu/(1+\nu)}$. We set $\mu=(1+\nu)\ln(1/\varepsilon)/(2\delta)$ and $\nu=\varepsilon/m$, which keeps both errors below $\varepsilon$ and fixes the carrier at $\hbar\omega/kT=\ln[1+m(1-\eta)/\varepsilon]$. The energy sent by both parties is then
\begin{equation}
E_{\rm q}=\frac{1+\varepsilon/m}{\delta\,\eta}\,\ln\frac1\varepsilon\,\ln\!\Big(1+\frac{m(1-\eta)}{\varepsilon}\Big)\,kT ,\label{eq:quantum}
\end{equation}
logarithmic in $n$. The photon number stays fixed while the price per photon grows as $\ln n$, because the thermal occupation at the carrier falls exponentially with $\hbar\omega/kT$. The signals are coherent states, and the quantum ingredients lie elsewhere. Joint detection lets the referee test equality without decoding either message. Field quantization makes the thermal occupation fall as $e^{-\hbar\omega/kT}$. A classical wave theory would put noise $kT$ in every mode at every frequency, and the gain would then stay a constant factor, as for the flat noise of Ref.~\cite{Lipka2020}.

\textit{Single-photon protocol.---}We analyze on the thermal channel the two-photon protocol of Jachura \textit{et al.}, which does not need a known absolute phase~\cite{Jachura2017}. Alice sends $N$ photons, each in the state $M^{-1/2}\sum_i(-1)^{c_i(x)}a_i^\dagger|0\rangle$ over $M$ time bins, as does Bob with $c(y)$. The referee overlaps the photons pairwise on a balanced beam splitter and answers ``equal'' unless some pair gives a click at both outputs. This test is the swap test in its Hong--Ou--Mandel form~\cite{HOM1987,GarciaEscartin2013}. A surviving pair coincides with probability $(1-s^2)/2$, where $s=1-2d(x,y)/M$ is the overlap of the two photons. With a code whose relative distances lie in $[\delta,1-\delta]$ and $M\simeq n/R(\delta)$ bins, $N=\ln(1/\varepsilon)/[2\delta(1-\delta)\eta^2]$ photons per sender suffice. A carrier at $\hbar\omega/kT=\ln[1+2(1-\eta)NM(8N+2)/\varepsilon^2]$ keeps the error added by thermal noise below $\varepsilon$~\cite{SM,Mandelstam1945}, for a total error of $2\varepsilon$. The energy $E_{\rm 1ph}=2N\hbar\omega$ is again logarithmic in $n$. This energy grows as $1/\eta^2$ with loss, against $1/\eta$ for the coherent-state protocol. At $\eta=0.8$ and total error $0.01$ it is three to four times $E_{\rm q}$ and falls below the classical bound for $n>1.8\times10^9$, with a ratio of $21$ at $n=10^{12}$. This protocol is nonclassical in the strict sense, since semiclassical theory cannot explain the suppression of coincidences on which the test relies. A global phase of either photon drops out of $s$, so the two sources need not share a phase. They must instead share a frequency to within the inverse duration of the codeword~\cite{SM}.

\textit{Separation.---}Dividing the classical bound by Eq.~\eqref{eq:quantum}, we have
\begin{equation}
\begin{split}
\frac{E_{\rm cl}}{E_{\rm q}}&\ge\frac{(1-\eta)\,\delta\ln2}{1+\varepsilon/m}\,\frac{F(n,\varepsilon)}{\ln\frac1\varepsilon\,\ln\big(1+\frac{m(1-\eta)}{\varepsilon}\big)}\\
&=\Omega\!\Big(\frac{\sqrt n}{\ln n}\Big) .
\end{split}\label{eq:ratio}
\end{equation}
The numbers below use the threshold test of Sec.~II of the SM~\cite{SM}, which agrees with Eq.~\eqref{eq:quantum} to the precision quoted. At $\varepsilon=0.01$ the two energies are equal near $n=2\times10^7$ for $\eta=0.5$ and $n=10^8$ for $\eta=0.8$. At $\eta=0.8$ the ratio is $79$ at $n=10^{12}$, $6.3\times10^3$ at $10^{16}$ and $4.5\times10^7$ at $10^{24}$, with carriers between $\hbar\omega=37\,kT$ and $66\,kT$. The single-photon protocol follows at a ratio three to four times smaller [Fig.~\ref{fig:regimes}(a)].

A general bound shows that the quantum energy cannot fall much further. Suppose the senders share neither randomness nor entanglement with each other or with the referee, and let the referee measure in any way. Given Alice's received state, the test must accept Bob's received state for $y=x$ and reject it for every other $y$. Bob's received ensemble therefore has a Holevo information of at least $d(1-\varepsilon\|\varepsilon+2^{-n})$ bits about $y$, where $d$ is the binary relative entropy. Equation~\eqref{eq:eomega} prices these bits, which gives $E_A+E_B\ge2d(1-\varepsilon\|\varepsilon+2^{-n})(1-\eta)\eta^{-1}kT\ln2$, about $9(1-\eta)\eta^{-1}kT$ at $\varepsilon=0.01$~\cite{SM}. At small $\eta$ the coherent-state protocol exceeds this floor mainly through the carrier factor $\ln[1+m(1-\eta)/\varepsilon]$. With the best known classical protocol, the best achievable ratio therefore lies between order $\sqrt n/\ln n$ and order $\sqrt n$. Thermal noise closes most of this window for the class of Eq.~\eqref{eq:quantum}. A zero-count test must keep many output ports nearly free of thermal photons, and a link that is quiet in many modes is a link at high frequency. For fixed coherent-state codewords, equal loss on both links at every frequency, a lossless passive interferometer and a zero-count test, we prove a floor of order $\ln(1/\varepsilon)\ln n\,kT/\eta$, within a factor of about three of Eq.~\eqref{eq:quantum} at $\varepsilon=0.01$~\cite{SM}. Within this class the ratio is of order $\sqrt n/\ln n$, and the logarithm is the cost of keeping many modes silent.

The frequency matters because the required photon number of the coherent-state protocol depends on $n$, $\eta$ and $\omega$ only through $\Lambda=n(1-\eta)\bar n(\omega)$~\cite{SM}. It stays flat for $\Lambda\ll1$ and grows as $21.4\sqrt\Lambda$ for $\Lambda\gg1$ in our threshold model at $\varepsilon=0.01$, the regime of Ref.~\cite{Lipka2020}. At a fixed carrier, increasing $n$ eventually pushes the protocol across $\Lambda=1$. In Fig.~\ref{fig:regimes}(b), any fixed carrier above $\hbar\omega\approx19\,kT$ beats the classical bound for all large $n$, but only by a constant. The ratio keeps growing along the optimal carrier, which rises as $\ln n$ and keeps $\Lambda$ below one.

\begin{figure}[t]
\includegraphics[width=\columnwidth]{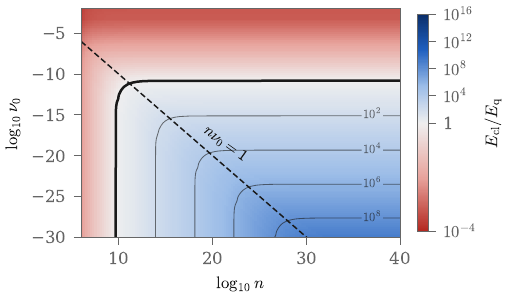}
\caption{Ratio of the classical bound to the quantum energy at $\eta=0.8$, $\varepsilon=0.01$ and optimal carrier, with a frequency-independent noise floor $\nu_0$ photons per mode. The thick line marks equal energies, the dashed line $n\nu_0=1$.}
\label{fig:floor}
\end{figure}

\textit{Noise floor.---}Detector dark counts and stray light add a background of $\nu_0$ photons per mode that, unlike thermal noise, does not fall with frequency. The background only strengthens the classical bound, since it lowers the information per photon. In the coherent-state protocol it caps the carrier's benefit once $m\nu_0$ reaches $\varepsilon$. For $n\nu_0\gg1$ the photon number grows as $\sqrt{n\nu_0}$. We computed the ratio across $n$ and $\nu_0$ (Fig.~\ref{fig:floor}). It grows as $\sqrt n/\ln n$ while the zero-count test works, slows down as $n\nu_0$ approaches one, and saturates above the line $n\nu_0=1$. At $\eta=0.8$ the saturated values are $190$ for $\nu_0=10^{-14}$ and $1.2\times10^6$ for $\nu_0=10^{-22}$, and they fall below one for $\nu_0>8.5\times10^{-10}$. When loss is strong this limit rises to $2.5\times10^{-8}$~\cite{SM}. Above the line the protocol behaves as in Ref.~\cite{Lipka2020}, whose noise is likewise flat in frequency and whose gain is a constant factor. The zero-count test also requires an interferometer visibility $V\ge1-\varepsilon/(2\mu)$, close to $0.999$, which does not depend on $n$ (Sec.~III of the SM~\cite{SM}).

\textit{Contrast with sampling.---}The energy advantage of post-selected boson sampling also grows until an imperfection stops it, but its ceiling moves with the classical algorithm, through faster exact samplers~\cite{CC2020,Senellart2026} and approximate samplers of lossy devices~\cite{GoJeong2026,Lim2026,Angrisani2026,Oszmaniec2018,GarciaPatron2019}, and with the conjectures behind them~\cite{SM}. In the comparison of two strings the hardware fixes the ceiling through quantities such as the transmissivity and the noise floor, which a classical algorithm cannot change.

\textit{Outlook.---}A test of the separation needs a carrier with $\hbar\omega$ of a few tens of $kT$, a noise floor below about $10^{-9}$ photons per mode at $\eta=0.8$, and a link with $\eta<1$ at every frequency the classical side could use. Dark counts enter the floor per mode as $D/B$, the dark-count rate divided by the bandwidth over which the codeword is spread. A detector with $D=0.11$~Hz read in 2.5~ns windows gives $\nu_0\approx3\times10^{-10}$~\cite{Guan2016}, for which the ratio at $n=10^{12}$ is 1.6 at $\eta=0.8$ and 7.3 for $\eta\ll1$. At this floor the threshold test applies, and the visibility of 0.96 already reached~\cite{Guan2016} lowers the ratio at $\eta=0.8$ only to 1.5~\cite{SM}. A fiber test bed of the kind used for quantum fingerprinting~\cite{Guan2016} could therefore observe the separation in signal energy with present detectors once $n$ exceeds about $4\times10^9$. Spread over a 4.4~THz band, the same dark counts give $2.5\times10^{-14}$.

Background light sets a floor that bandwidth cannot lower. A ground receiver of a deep-space link sees about $5.6\times10^{-8}$ photons per mode at night~\cite{Jarzyna2025}, above the limit of $2.5\times10^{-8}$ for strong loss. Links between spacecraft come closest to the model, since zodiacal light seen from space gives only about $10^{-14}$ per mode at 1.5~$\mu$m~\cite{Kelsall1998}. For a referee above the atmosphere we take a floor of $10^{-13}$, which also covers dark counts. At $\eta\ll1$ the ratio at $n=10^{12}$ is then about 140, or 21~dB of link margin, and 9 after the 250 reference photons per sender that one phase lock needs~\cite{SM}. A channel between the senders could carry a common seed, so each sender runs its own stabilized laser and the referee tracks their relative phase with reference light. With silicon-cavity lasers~\cite{Matei2017} that phase stays within the required 0.045~rad for about 0.15~s. Over a 4.4~THz band the ratio with reference light included then peaks at about 5 near $n=4\times10^{11}$, and the peak rises with the bandwidth times this time~\cite{SM}.

\textit{Discussion.---}The comparison of two strings over a lossy optical link gives an energy advantage that grows with the size of an explicit task up to a ceiling set by the hardware. It holds against every classical protocol that uses private coins and errs with probability at most $\varepsilon$ on every input. The same separation governs what the referee learns. Arrazola and Touchette showed that such a protocol reveals order $\sqrt n$ bits for some input distribution, whereas the coherent-state protocol reveals $O(\log n)$~\cite{Arrazola2016}. When loss is strong, the energy ratio equals the ratio of the revealed bits (Sec.~VI of the SM~\cite{SM}), and neither bound depends on the computing power of the referee.

The energy advantage has practical value where the data can still be chosen after any public randomness appears and the senders share no secret, as in open networks between parties meeting for the first time. There a classical protocol pays order $\sqrt n\,kT/\eta$ per comparison when loss is strong. At $n=10^{12}$ the quantum protocol then pays about as much signal energy as two 256-bit hashes, whose collision resistance is a conjecture. The main hardware condition is a low background, below about $10^{-9}$ photons per mode at $\eta=0.8$. On a lossy optical link at finite temperature that meets it, the signal energy needed to compare two data strings differs between quantum and classical protocols by a proved gap. Classical algorithms cannot remove it.

\begin{acknowledgments}
The author thanks the Universit\`a degli Studi di Palermo for support. The author is grateful to the European Union and the Region R\'eunion, France (POE FEDER 2021--2027, n\textsuperscript{o}~2025-0954-007180) for the funding support.
\end{acknowledgments}

\textit{Data availability.---}The code that produces all figures and tables is openly available~\cite{KamCode}.

\textit{Use of AI tools.---}The author used Claude Opus 5.5 (Anthropic) to assist with the calculations, the text, the scripts and the reference checks. The author checked all of them and takes full responsibility for the content.


\begin{thebibliography}{99}
\bibitem{Auffeves2022} A. Auff\`eves, PRX Quantum \textbf{3}, 020101 (2022).
\bibitem{FellousAsiani2023} M. Fellous-Asiani, J. H. Chai, Y. Thonnart, H. K. Ng, R. S. Whitney, and A. Auff\`eves, PRX Quantum \textbf{4}, 040319 (2023).
\bibitem{Jaschke2023} D. Jaschke and S. Montangero, Is quantum computing green? An estimate for an energy-efficiency quantum advantage, Quantum Sci. Technol. \textbf{8}, 025001 (2023).
\bibitem{Ramos2026} P. Ramos, M. Pezzutto, and Y. Omar, Unveiling energetic advantage in superconducting cat-qubits quantum computation, arXiv:2605.19854.
\bibitem{Aaronson2013} S. Aaronson and A. Arkhipov, Theory Comput. \textbf{9}, 143 (2013).
\bibitem{Soret2026} A. Soret, N. Dridi, S. C. Wein, V. Giesz, S. Mansfield, and P.-E. Emeriau, Phys. Rev. Lett. \textbf{137}, 230602 (2026).
\bibitem{CC2018} P. Clifford and R. Clifford, in \textit{Proceedings of the Twenty-Ninth Annual ACM-SIAM Symposium on Discrete Algorithms (SODA 2018)} (SIAM, Philadelphia, 2018), p.~146.
\bibitem{GoJeong2026} B. Go and H. Jeong, Polynomial-time classical simulation of BosonSampling under any constant-fraction photon loss, arXiv:2610.27065.
\bibitem{Lim2026} Y. Lim, Boson sampling is fragile to loss, arXiv:2611.01434.
\bibitem{Angrisani2026} A. Angrisani and H. Mhiri, Polynomial-time classical simulation of boson and fermion sampling under thermal loss, arXiv:2611.08444.
\bibitem{Buhrman2001} H. Buhrman, R. Cleve, J. Watrous, and R. de Wolf, Phys. Rev. Lett. \textbf{87}, 167902 (2001).
\bibitem{Newman1996} I. Newman and M. Szegedy, in \textit{Proceedings of the 28th ACM Symposium on Theory of Computing} (ACM, 1996), p. 561.
\bibitem{Babai1997} L. Babai and P. G. Kimmel, in \textit{Proceedings of the 12th IEEE Conference on Computational Complexity} (IEEE, 1997), p. 239.
\bibitem{Ambainis1996} A. Ambainis, Algorithmica \textbf{16}, 298 (1996).
\bibitem{Raz1999} R. Raz, in \textit{Proceedings of the 31st ACM Symposium on Theory of Computing} (ACM, 1999), p. 358.
\bibitem{Gavinsky2008} D. Gavinsky, J. Kempe, I. Kerenidis, R. Raz, and R. de Wolf, SIAM J. Comput. \textbf{38}, 1695 (2008).
\bibitem{Buhrman2010} H. Buhrman, R. Cleve, S. Massar, and R. de Wolf, Rev. Mod. Phys. \textbf{82}, 665 (2010).
\bibitem{Kretschmer2025} W. Kretschmer \textit{et al.}, Demonstrating an unconditional separation between quantum and classical information resources, arXiv:2509.07255.
\bibitem{Meier2025} F. Meier and H. Yamasaki, PRX Energy \textbf{4}, 023008 (2025).
\bibitem{Arrazola2014} J. M. Arrazola and N. L\"utkenhaus, Phys. Rev. A \textbf{89}, 062305 (2014).
\bibitem{Arrazola2014b} J. M. Arrazola and N. L\"utkenhaus, Phys. Rev. A \textbf{90}, 042335 (2014).
\bibitem{Xu2015} F. Xu, J. M. Arrazola, K. Wei, W. Wang, P. Palacios-Avila, C. Feng, S. Sajeed, N. L\"utkenhaus, and H.-K. Lo, Nat. Commun. \textbf{6}, 8735 (2015).
\bibitem{Zhong2021} X. Zhong, F. Xu, H.-K. Lo, and L. Qian, Nat. Commun. \textbf{12}, 4464 (2021).
\bibitem{Kumar2019} N. Kumar, I. Kerenidis, and E. Diamanti, Nat. Commun. \textbf{10}, 4152 (2019).
\bibitem{Guan2016} J.-Y. Guan \textit{et al.}, Phys. Rev. Lett. \textbf{116}, 240502 (2016).
\bibitem{Lipka2020} M. Lipka, M. Jarzyna, and K. Banaszek, IEEE J. Sel. Areas Commun. \textbf{38}, 496 (2020).
\bibitem{Pierce1978} J. R. Pierce, IEEE Trans. Commun. \textbf{26}, 1819 (1978).
\bibitem{Marwah2020} A. Marwah and D. Touchette, Optical quantum communication complexity in the simultaneous-message-passing model, arXiv:2010.03195.
\bibitem{Verdu1990} S. Verd\'u, IEEE Trans. Inf. Theory \textbf{36}, 1019 (1990).
\bibitem{Ding2019} D. Ding, D. S. Pavlichin, and M. M. Wilde, IEEE Trans. Inf. Theory \textbf{65}, 418 (2019).
\bibitem{Jarzyna2017} M. Jarzyna, Phys. Rev. A \textbf{96}, 032340 (2017).
\bibitem{Jachura2017} M. Jachura, M. Lipka, M. Jarzyna, and K. Banaszek, Opt. Express \textbf{25}, 27475 (2017).
\bibitem{SM} See Supplemental Material at [URL will be inserted by publisher] for complete proofs, numerical methods with a second implementation, and the boson-sampling analysis, which includes Refs.~\cite{RenemaPRL2018,Renema2018,CW2023,GRW2008,Glaser2014,Yin2017,Hoeffding1963,Chernoff1952,Varshamov1957,Husimi1940,Kaushal2017,Corning2025,Shor1997,ProosZalka2003,Coddington2009,Lu2018,GLM2011,Smith2009,TPM2015,Cortese2020,Setchfield2024,Kelsall1998,Shen2022,Giorgetta2013,Jang2015,DSOC,NASA2024,Timurdogan2014,deCea2021,Yuan2024,Spielman1996,Goorden2014,WangYu2005,Stevens2017,HJMR2010,LiElGamal2018}.
\bibitem{Yehia2024} R. Yehia, Y. Pi\'etri, C. Pascual-Garc\'ia, P. Lefebvre, and F. Centrone, Energetic analysis of emerging quantum communication protocols, arXiv:2410.10661.
\bibitem{Guha2011} S. Guha, Phys. Rev. Lett. \textbf{106}, 240502 (2011).
\bibitem{Mandel1964} L. Mandel, E. C. G. Sudarshan, and E. Wolf, Proc. Phys. Soc. \textbf{84}, 435 (1964).
\bibitem{HOM1987} C. K. Hong, Z. Y. Ou, and L. Mandel, Phys. Rev. Lett. \textbf{59}, 2044 (1987).
\bibitem{Bartlett2007} S. D. Bartlett, T. Rudolph, and R. W. Spekkens, Rev. Mod. Phys. \textbf{79}, 555 (2007).
\bibitem{Newman1991} I. Newman, Inf. Process. Lett. \textbf{39}, 67 (1991).
\bibitem{KN1997} E. Kushilevitz and N. Nisan, \textit{Communication Complexity} (Cambridge University Press, Cambridge, 1997).
\bibitem{Arrazola2016} J. M. Arrazola and D. Touchette, Quantum advantage on information leakage for equality, arXiv:1607.07516.
\bibitem{Chakrabarti2001} A. Chakrabarti, Y. Shi, A. Wirth, and A. Yao, in \textit{Proceedings of the 42nd IEEE Symposium on Foundations of Computer Science} (IEEE, 2001), p. 270.
\bibitem{BarYossef2004} Z. Bar-Yossef, T. S. Jayram, R. Kumar, and D. Sivakumar, J. Comput. Syst. Sci. \textbf{68}, 702 (2004).
\bibitem{Braverman2012} M. Braverman, in \textit{Proceedings of the 44th ACM Symposium on Theory of Computing} (ACM, 2012), p. 505.
\bibitem{Holevo1973} A. S. Holevo, Probl. Inf. Transm. \textbf{9}, 177 (1973).
\bibitem{Weedbrook2012} C. Weedbrook, S. Pirandola, R. Garc\'ia-Patr\'on, N. J. Cerf, T. C. Ralph, J. H. Shapiro, and S. Lloyd, Rev. Mod. Phys. \textbf{84}, 621 (2012).
\bibitem{Giovannetti2004} V. Giovannetti, S. Guha, S. Lloyd, L. Maccone, J. H. Shapiro, and H. P. Yuen, Phys. Rev. Lett. \textbf{92}, 027902 (2004).
\bibitem{Giovannetti2015} V. Giovannetti, A. S. Holevo, and R. Garc\'ia-Patr\'on, Commun. Math. Phys. \textbf{334}, 1553 (2015).
\bibitem{Giovannetti2014} V. Giovannetti, R. Garc\'ia-Patr\'on, N. J. Cerf, and A. S. Holevo, Nat. Photon. \textbf{8}, 796 (2014).
\bibitem{Banaszek2020} K. Banaszek, L. Kunz, M. Jachura, and M. Jarzyna, Quantum limits in optical communications, arXiv:2002.05766.
\bibitem{Jarzyna2019} M. Jarzyna, Attaining classical capacity per unit cost of noisy bosonic Gaussian channels, arXiv:1912.09931.
\bibitem{Caves1994} C. M. Caves and P. D. Drummond, Rev. Mod. Phys. \textbf{66}, 481 (1994).
\bibitem{Landauer1961} R. Landauer, IBM J. Res. Dev. \textbf{5}, 183 (1961).
\bibitem{Bennett1982} C. H. Bennett, Int. J. Theor. Phys. \textbf{21}, 905 (1982).
\bibitem{Landauer1996} R. Landauer, Science \textbf{272}, 1914 (1996).
\bibitem{Gilbert1952} E. N. Gilbert, Bell Syst. Tech. J. \textbf{31}, 504 (1952).
\bibitem{GarciaEscartin2013} J. C. Garcia-Escartin and P. Chamorro-Posada, Phys. Rev. A \textbf{87}, 052330 (2013).
\bibitem{Mandelstam1945} L. Mandelstam and I. Tamm, J. Phys. USSR \textbf{9}, 249 (1945).
\bibitem{CC2020} P. Clifford and R. Clifford, Faster classical Boson Sampling, arXiv:2005.04214.
\bibitem{Senellart2026} J. Senellart, B. Stott, S. Wein, E. Cuenca Gomez, P. Senellart, S. Mansfield, and P.-E. Emeriau, The simulability frontiers of photonic quantum computing, arXiv:2611.12876.
\bibitem{Oszmaniec2018} M. Oszmaniec and D. J. Brod, New J. Phys. \textbf{20}, 092002 (2018).
\bibitem{GarciaPatron2019} R. Garc\'ia-Patr\'on, J. J. Renema, and V. Shchesnovich, Quantum \textbf{3}, 169 (2019).
\bibitem{Jarzyna2025} M. Jarzyna, L. Kunz, W. Zwoli\'nski, M. Jachura, and K. Banaszek, Photon information efficiency limits in deep-space optical communications, arXiv:2503.13161.
\bibitem{Kelsall1998} T. Kelsall \textit{et al.}, Astrophys. J. \textbf{508}, 44 (1998).
\bibitem{Matei2017} D. G. Matei \textit{et al.}, Phys. Rev. Lett. \textbf{118}, 263202 (2017).
\bibitem{KamCode} C.-F. Kam, Code for ``Conjecture-free quantum energy advantage in comparing distant data,'' version 1.0, Zenodo (2026), \url{https://doi.org/10.5281/zenodo.25663554}.
\bibitem{RenemaPRL2018} J. J. Renema, A. Menssen, W. R. Clements, G. Triginer, W. S. Kolthammer, and I. A. Walmsley, Phys. Rev. Lett. \textbf{120}, 220502 (2018).
\bibitem{Renema2018} J. J. Renema, V. Shchesnovich, and R. Garc\'ia-Patr\'on, Classical simulability of noisy boson sampling, arXiv:1809.01953.
\bibitem{CW2023} U. Chabaud and M. Walschaers, Phys. Rev. Lett. \textbf{130}, 090602 (2023).
\bibitem{GRW2008} D. Gavinsky, O. Regev, and R. de Wolf, Simultaneous communication protocols with quantum and classical messages, Chicago J. Theor. Comput. Sci. \textbf{2008} (2008), arXiv:0807.2758.
\bibitem{Glaser2014} A. Glaser, B. Barak, and R. J. Goldston, Nature \textbf{510}, 497 (2014).
\bibitem{Yin2017} J. Yin \textit{et al.}, Science \textbf{356}, 1140 (2017).
\bibitem{Hoeffding1963} W. Hoeffding, J. Am. Stat. Assoc. \textbf{58}, 13 (1963).
\bibitem{Chernoff1952} H. Chernoff, Ann. Math. Stat. \textbf{23}, 493 (1952).
\bibitem{Varshamov1957} R. R. Varshamov, Dokl. Akad. Nauk SSSR \textbf{117}, 739 (1957).
\bibitem{Husimi1940} K. Husimi, Proc. Phys. Math. Soc. Jpn. \textbf{22}, 264 (1940).
\bibitem{Kaushal2017} H. Kaushal and G. Kaddoum, IEEE Commun. Surv. Tutor. \textbf{19}, 57 (2017).
\bibitem{Corning2025} Corning Inc., Corning SMF-28e+ optical fiber, product information PI1463 (July 2025), \url{https://www.corning.com/media/worldwide/coc/documents/Fiber/product-information-sheets/PI-1463-AEN.pdf}.
\bibitem{Shor1997} P. W. Shor, SIAM J. Comput. \textbf{26}, 1484 (1997).
\bibitem{ProosZalka2003} J. Proos and C. Zalka, Quantum Inf. Comput. \textbf{3}, 317 (2003).
\bibitem{Coddington2009} I. Coddington, W. C. Swann, L. Nenadovic, and N. R. Newbury, Nat. Photon. \textbf{3}, 351 (2009).
\bibitem{Lu2018} H.-H. Lu, J. M. Lukens, N. A. Peters, B. P. Williams, A. M. Weiner, and P. Lougovski, Optica \textbf{5}, 1455 (2018).
\bibitem{GLM2011} V. Giovannetti, S. Lloyd, and L. Maccone, Nat. Photon. \textbf{5}, 222 (2011).
\bibitem{Smith2009} A. M. Smith, M. C. Mancini, and S. Nie, Nat. Nanotechnol. \textbf{4}, 710 (2009).
\bibitem{TPM2015} ISO/IEC 11889-1:2015, \textit{Information technology---Trusted platform module library---Part 1: Architecture} (International Organization for Standardization, Geneva, 2015).
\bibitem{Cortese2020} A. J. Cortese \textit{et al.}, Proc. Natl. Acad. Sci. USA \textbf{117}, 9173 (2020).
\bibitem{Setchfield2024} K. Setchfield, A. Gorman, A. H. R. W. Simpson, M. G. Somekh, and A. J. Wright, J. Biomed. Opt. \textbf{29}, 010901 (2024).
\bibitem{Shen2022} Q. Shen \textit{et al.}, Nature \textbf{610}, 661 (2022).
\bibitem{Giorgetta2013} F. R. Giorgetta, W. C. Swann, L. C. Sinclair, E. Baumann, I. Coddington, and N. R. Newbury, Nat. Photon. \textbf{7}, 434 (2013).
\bibitem{Jang2015} M. Jang, H. Ruan, I. M. Vellekoop, B. Judkewitz, E. Chung, and C. Yang, Biomed. Opt. Express \textbf{6}, 72 (2015).
\bibitem{DSOC} NASA, Deep Space Optical Communications (DSOC) fact sheet, \url{https://discovery.larc.nasa.gov/pdf_files/32_DSOC-FactSheet.pdf}.
\bibitem{NASA2024} NASA Jet Propulsion Laboratory, NASA's laser comms demo makes deep space record, completes first phase (2024), \url{https://www.jpl.nasa.gov/news/nasas-laser-comms-demo-makes-deep-space-record-completes-first-phase/}.
\bibitem{Timurdogan2014} E. Timurdogan, C. M. Sorace-Agaskar, J. Sun, E. S. Hosseini, A. Biberman, and M. R. Watts, Nat. Commun. \textbf{5}, 4008 (2014).
\bibitem{deCea2021} M. de Cea, A. H. Atabaki, and R. J. Ram, Nat. Commun. \textbf{12}, 2326 (2021).
\bibitem{Yuan2024} Y. Yuan, Y. Peng, W. V. Sorin, S. Cheung, Z. Huang, D. Liang, M. Fiorentino, and R. G. Beausoleil, Nat. Commun. \textbf{15}, 918 (2024).
\bibitem{Spielman1996} D. A. Spielman, IEEE Trans. Inf. Theory \textbf{42}, 1723 (1996).
\bibitem{Goorden2014} S. A. Goorden, M. Horstmann, A. P. Mosk, B. \v{S}kori\'c, and P. W. H. Pinkse, Optica \textbf{1}, 421 (2014).
\bibitem{WangYu2005} X. Wang and H. Yu, in \textit{Advances in Cryptology -- EUROCRYPT 2005}, Lecture Notes in Computer Science Vol.~3494 (Springer, Berlin, 2005), p.~19.
\bibitem{Stevens2017} M. Stevens, E. Bursztein, P. Karpman, A. Albertini, and Y. Markov, in \textit{Advances in Cryptology -- CRYPTO 2017}, Lecture Notes in Computer Science Vol.~10401 (Springer, Cham, 2017), p.~570.
\bibitem{HJMR2010} P. Harsha, R. Jain, D. McAllester, and J. Radhakrishnan, IEEE Trans. Inf. Theory \textbf{56}, 438 (2010).
\bibitem{LiElGamal2018} C. T. Li and A. El Gamal, IEEE Trans. Inf. Theory \textbf{64}, 6967 (2018).
\end{thebibliography}
\end{document}


\title{Supplemental Material for ``Conjecture-free quantum energy advantage in comparing distant data''}

\author{Chon-Fai Kam}
\affiliation{Dipartimento di Fisica e Chimica ``Emilio Segr\`e'', Universit\`a degli Studi di Palermo, Via Archirafi 36, I-90123 Palermo, Italy}
\affiliation{DSIMB, Inserm, BIGR U1134, Universit\'e Paris Cit\'e \& Universit\'e de La R\'eunion, 75015 Paris, France}

\maketitle

The Letter states that on a lossy optical link at finite temperature a quantum protocol compares two long data strings with less signal energy than any classical-message protocol with private coins. Classical algorithms cannot reduce the factor between the two energies. Section~\ref{sec:proofs} contains all proofs, namely the classical lower bound, the energies of two quantum protocols that beat it, and two lower bounds on the quantum energy. Section~\ref{sec:numerics} documents how we computed the numbers quoted in the Letter. Section~\ref{sec:floor} shows that a noise floor constant in frequency caps the ratio and evaluates the cap for present detectors. Section~\ref{sec:bs} contrasts the result with boson sampling, where the ceiling also depends on the classical algorithm. Section~\ref{sec:scope} states the assumptions under which the separation holds and what each one costs. Section~\ref{sec:deep} applies the result to deep-space optical links and to other settings that meet these assumptions. Sections~\ref{sec:bs} and~\ref{sec:deep} can be read independently of each other.

\section{Proofs}\label{sec:proofs}

The classical bound combines two facts. A classical protocol for equality must reveal order $\sqrt n$ bits about the inputs, and each revealed bit costs at least $(1-\eta)\eta^{-1}kT\ln2$ on a lossy thermal link. Two quantum protocols then reach an energy of order $kT\ln n$ at fixed $\eta$, and two lower bounds limit how far the quantum energy can fall.

\subsection{Classical protocols and leaked information}\label{sec:class}

A lower bound that covers every classical protocol needs a precise definition of the class. Alice holds $x$ from a finite set $U$ and Bob holds $y$ from a finite set $V$. Each sends one message to a referee, who must output $f(x,y)$ for a Boolean function $f$, possibly defined only on a subset of $U\times V$. A protocol has error $\varepsilon$ if every allowed input pair is answered wrongly with probability at most $\varepsilon$. Equality on $U=V=\{0,1\}^n$, written $\EQ$, is the main example. Alice and Bob use private coins, and neither shares randomness or entanglement with the other or with the referee. Shared entanglement would supply a shared seed through local measurements, and entanglement with the referee would raise the capacity of the links above the bound of Lemma~\ref{lem:holevo}.

A sender may use any finite number of modes, mode $j$ at angular frequency $\omega_j$, and may prepare any states, including squeezed states and states entangled across its own modes. Each mode crosses a thermal attenuator with transmissivity $\eta_j\le\eta<1$ and environment temperature $T>0$. The attenuator maps a state with mean photon number $N$ to one with mean photon number $\eta_jN+\nu_j$, where
\begin{equation}
\nu_j=(1-\eta_j)\,\bar n(\omega_j),\qquad\bar n(\omega)=\big(e^{\hbar\omega/kT}-1\big)^{-1}.\label{eq:nu}
\end{equation}
The baths of different modes and of the two links are independent of each other and of all coins. Modes with $\eta_j=0$ carry no information and are left out. The energy $E_A$ of Alice is the largest, over inputs $x$, of the mean sent energy $\sum_j\hbar\omega_j\,\mathrm{tr}(\rho_xa_j^\dagger a_j)$ averaged over her private randomness, and $E_B$ is defined in the same way.

A protocol is called classical when the referee measures Alice's received system alone and Bob's received system alone, each with a measurement fixed in advance. The referee then decides from the two outcomes and private randomness. The referee may also draw each measurement at random with independent coins for the two links, because each coin is then part of the outcome on its link. A coin common to both measurements acts as shared randomness and is excluded, unless the error is at most $\varepsilon$ for each of its values.

A referee cannot decide equality unless the two messages carry enough information about the inputs. Two published results quantify this requirement. The first fixes the growth with $n$, and the second supplies the constants.

Chakrabarti, Shi, Wirth and Yao define the informational cost of a private-coin simultaneous-message protocol with finite messages and a deterministic referee as $I(X;M_A)+I(Y;M_B)$ for $X$ and $Y$ independent and uniform on $\{0,1\}^n$~\cite{Chakrabarti2001}. Their Main Lemma states that every such protocol computing $f$ with error at most $1/3$ has cost $\Omega(\tilde C(f))-O(\log n)$ [Ref.~\cite{Chakrabarti2001}, Lemma~1.4]. Here $\tilde C(f)$ is the smallest simultaneous-message complexity of $f$ restricted to $W\times W$, over sets $W$ of inputs with $|W|\ge2^{n+1}/3$. For equality the restricted function costs at least half of the unrestricted one, so the informational cost is $\Omega(\sqrt n)-O(\log n)$ [Ref.~\cite{Chakrabarti2001}, Sec.~4.1, in the proof of Theorem~1.2]. Their referee is deterministic, and a probabilistic referee can be made deterministic at the cost of at most doubling the error.

Arrazola and Touchette~\cite{AT} supply the constants that this result leaves open. For a classical simultaneous-message protocol for equality with finite message alphabets and private randomness, whose error is at most $\varepsilon$ on every input pair, the leakage $\max_\pi I(XY;M_AM_B)$ over input distributions $\pi$ obeys
\begin{equation}
\max_\pi I(XY;M_AM_B)\ \ge\ F(n,\varepsilon)=\sup_{\delta_1,\delta_2}\Big\{\delta_1\big(2\sqrt{g_3(\varepsilon')}\sqrt n-g_3(\varepsilon')-g_2(n,n,\delta_2)-10\big)-2g_1(2n)\Big\},\label{eq:AT}
\end{equation}
with $\delta_1,\delta_2>0$, $\varepsilon'=\varepsilon+\delta_1+\delta_2<1/2$, $g_1(x)=2\log_2(x+1)+10$, $g_2(x,y,z)=2\log_2\big(2(x+y)/(z^2\log_2e)+1\big)+2$ and $g_3(x)=2(1/2-x)^2\log_2e$. At $\varepsilon=0.01$ the expression is negative for $n\lesssim3.4\times10^5$. For large $n$ it approaches $0.849\,(1/2-\varepsilon)^2\sqrt n$. Section~\ref{sec:numerics} lists its values.

The growth of the separation follows from Ref.~\cite{Chakrabarti2001} alone. Equation~\eqref{eq:AT} fixes the constants, among them the crossover, the input size at which the classical bound and the quantum energy are equal. The next three paragraphs trace these constants to their sources, and a reader who accepts Eq.~\eqref{eq:AT} can continue with Lemma~\ref{lem:mono}.

Equation~\eqref{eq:AT} is Theorem~2 of the preprint~\cite{AT}, which converts a lower bound on communication into a lower bound on leakage [Ref.~\cite{AT}, Sec.~4]. Its Lemma~8 adapts the argument of Babai and Kimmel~\cite{Babai1997} in the form given by Gavinsky, Regev and de Wolf~\cite{GRW2008}. It bounds the private-coin communication of equality from below by $2\sqrt{g_3(\varepsilon')}\sqrt n-g_3(\varepsilon')-6$, with $g_3$ coming from a Hoeffding step~\cite{Hoeffding1963} that derandomizes one sender. Its Lemma~7, which is Eq.~\eqref{eq:ILCC} below, performs the conversion. It subtracts $g_2+4$ from the communication, multiplies the result by $\delta_1$ and subtracts $2g_1$. The constant $10$ in Eq.~\eqref{eq:AT} is the sum of $6$ and $4$.

The factor $\delta_1$ comes from a Markov step, $g_2$ from a Newman-type replacement of shared by private randomness, and $g_1$ from a compression lemma based on one-shot channel simulation. Harsha \textit{et al.}~\cite{HJMR2010} prove that lemma with an unspecified additive constant. The explicit constant in $g_1$ still holds, because Li and El Gamal simulate a channel of capacity $C$ exactly, for every input, with at most $C+\log_2(C+1)+5$ bits on average~\cite{LiElGamal2018}.

The leakage in Ref.~\cite{AT} is $I(XY;M_AM_BR_CR_{AC}R_{BC})$, where $R_C$ is the referee's private randomness and $R_{AC},R_{BC}$ are shared between each sender and the referee. All three are independent of the inputs. In the classical protocols considered here $R_{AC}$ and $R_{BC}$ are absent and $R_C$ does not enter the messages. The leakage therefore reduces to $I(XY;M_AM_B)$, and Eq.~\eqref{eq:AT} applies to these protocols as a special case.

\subsection{Classical energy bound}\label{sec:clbound}

A classical protocol could try to save energy through its choice of frequency. Lemma~\ref{lem:mono} shows that the energy per bit of the thermal-loss channel is lowest at low frequency, where it equals $(1-\eta)\eta^{-1}kT\ln2$.

\begin{lemma}\label{lem:mono}
For $\omega>0$ and $t\in(0,1)$ define
\begin{equation}
e_t(\omega)=\frac{\hbar\omega}{t\log_2\!\big(1+1/[(1-t)\bar n(\omega)]\big)}.\label{eq:e}
\end{equation}
Then $e_t(\omega)$ decreases strictly in $t$, increases strictly in $\omega$, and $\inf_{\omega>0}e_\eta(\omega)=\lim_{\omega\to0}e_\eta(\omega)=(1-\eta)\eta^{-1}kT\ln2$.
\end{lemma}

\begin{proof}
Write $x=\hbar\omega/kT$, so that $1/\bar n(\omega)=e^x-1$. The denominator of Eq.~\eqref{eq:e} is the product of $t$ and $\log_2(1+1/[(1-t)\bar n])$. Both factors are positive and grow with $t$, the second because $1-t$ decreases. Hence $e_t(\omega)$ decreases strictly in $t$.

At $t=\eta$ one has
\begin{equation}
1+\frac{1}{(1-\eta)\bar n}=1+\frac{e^x-1}{1-\eta}=\frac{e^x-\eta}{1-\eta}.
\end{equation}
With $\log_2y=\ln y/\ln2$ and $\hbar\omega=x\,kT$ this gives
\begin{equation}
e_\eta(\omega)=kT\ln2\,\frac{x}{\eta f(x)},\qquad f(x)=\ln\frac{e^x-\eta}{1-\eta}.
\end{equation}
The function $f$ vanishes at $x=0$, and its derivatives are
\begin{equation}
f'(x)=\frac{e^x}{e^x-\eta}>0,\qquad f''(x)=-\frac{\eta e^x}{(e^x-\eta)^2}<0 .\label{eq:fpp}
\end{equation}
Since $f(0)=0$, we can write $f(x)/x=\int_0^1f'(ux)\,du$. The integrand decreases strictly in $x$ for every $u\in(0,1]$, because $f'$ decreases strictly. Hence $f(x)/x$ decreases strictly, $x/f(x)$ increases strictly, and $e_\eta(\omega)$ increases strictly in $\omega$. As $x\to0$ the ratio $f(x)/x$ tends to $f'(0)=1/(1-\eta)$, so $e_\eta(\omega)$ tends to $(1-\eta)\eta^{-1}kT\ln2$. Because $e_\eta$ is increasing, this limit is its infimum over $\omega>0$.
\end{proof}

The frequency argument needs a bound on how much information a given number of photons can carry through one link.

\begin{lemma}\label{lem:holevo}
Let Alice's message states $\rho_x$ occur with probabilities $p_x$, and let $N_j$ be the mean photon number in mode $j$ averaged over $x$. Any measurement on the received system with outcome $A$ satisfies
\begin{equation}
I(X;A)\le\sum_j\eta_j\log_2(1+1/\nu_j)\,N_j .\label{eq:holevo}
\end{equation}
\end{lemma}

\begin{proof}
Write $\Phi=\bigotimes_j\Phi_j$ for the channel and $\bar\rho=\sum_xp_x\rho_x$ for the average sent state. The referee measures $\Phi(\rho_x)$, so the Holevo bound~\cite{Holevo1973} gives
\begin{equation}
I(X;A)\le S\big(\Phi(\bar\rho)\big)-\sum_xp_x\,S\big(\Phi(\rho_x)\big).
\end{equation}

We bound the first term from above. Let $\sigma_j$ be the reduced state of $\Phi(\bar\rho)$ on mode $j$. Subadditivity gives $S(\Phi(\bar\rho))\le\sum_jS(\sigma_j)$. The attenuator maps a mean photon number $N$ to $\eta_jN+\nu_j$, so $\sigma_j$ has mean photon number $\eta_jN_j+\nu_j$. At fixed mean photon number $t$ the thermal state has the largest entropy, $g(t)=(t+1)\log_2(t+1)-t\log_2t$. Hence
\begin{equation}
S\big(\Phi(\bar\rho)\big)\le\sum_jg(\eta_jN_j+\nu_j).
\end{equation}

We bound the second term from below. Each $\Phi_j$ is a phase-covariant Gaussian channel. For a tensor product of such channels with mode-dependent parameters, the minimum output entropy over input states with finite second moments is reached by the vacuum [Ref.~\cite{GHG}, Proposition~4 and Eq.~(27) of the arXiv version, arXiv:1312.2251v2]. The vacuum leaves mode $j$ in a thermal state with mean photon number $\nu_j$, so the minimum is $\sum_jg(\nu_j)$. States of finite mean energy have finite second moments, and therefore $S(\Phi(\rho_x))\ge\sum_jg(\nu_j)$ for every $x$.

Together,
\begin{equation}
I(X;A)\le\sum_j\big[g(\eta_jN_j+\nu_j)-g(\nu_j)\big]\le\sum_j\eta_jg'(\nu_j)N_j .\label{eq:concave}
\end{equation}
The second inequality uses $g(a+b)-g(b)\le g'(b)\,a$ for $a\ge0$, which holds because $g''(t)=-1/[t(t+1)\ln2]<0$. Finally $g'(t)=\log_2(1+1/t)$.
\end{proof}

The two lemmas combine into the classical bound. The proof splits the leaked information between the two links, bounds each part by the photons sent, and prices each photon with Lemma~\ref{lem:mono}.

\begin{theorem}\label{thm:classical}
For a classical protocol $\Pi$ let $\mathrm{IL}(\Pi)=\sup_\pi I(XY;AB)$ be the largest information that its two outcomes carry about the inputs, over input distributions $\pi$, and let $\mathrm{IL}(f,\varepsilon)$, a form of information complexity~\cite{Chakrabarti2001,Braverman2012}, be the infimum of $\mathrm{IL}(\Pi)$ over classical protocols that compute $f$ with error $\varepsilon$ over these channels. Every such protocol satisfies
\begin{equation}
E_A+E_B\ \ge\ \mathrm{IL}(f,\varepsilon)\,\frac{1-\eta}{\eta}\,kT\ln2\label{eq:general}
\end{equation}
for any finite number of modes and any choice of frequencies.
\end{theorem}

\begin{proof}
Fix a classical protocol $\Pi$ that computes $f$ with error $\varepsilon$, and fix $\gamma>0$. By definition $\mathrm{IL}(\Pi)\ge\mathrm{IL}(f,\varepsilon)$, so some input distribution $\pi$ satisfies $I(XY;AB)\ge\mathrm{IL}(f,\varepsilon)-\gamma$.

Given Alice's input, the outcome $A$ depends only on her private coins, her channel and the measurement on her link. These three are independent of $(X,Y)$, and the two links have independent baths, so $A$ is independent of $Y$ given $X$. In the same way $B$ is independent of $(X,A)$ given $Y$. The chain rule then gives $I(XY;A)=I(X;A)+I(Y;A|X)=I(X;A)$ and
\begin{equation}
I(XY;B|A)\le I(XYA;B)=I(Y;B)+I(XA;B|Y)=I(Y;B).
\end{equation}
Hence
\begin{equation}
I(XY;AB)=I(XY;A)+I(XY;B|A)\le I(X;A)+I(Y;B).\label{eq:split}
\end{equation}

Let $N_j$ be the mean photon number that Alice sends in mode $j$, averaged over $\pi$ and her coins. Lemma~\ref{lem:holevo} with $p_x$ the marginal of $\pi$ on $X$ gives $I(X;A)\le\sum_j\eta_j\log_2(1+1/\nu_j)N_j$. By Eq.~\eqref{eq:e} the coefficient equals $\hbar\omega_j/e_{\eta_j}(\omega_j)$. Lemma~\ref{lem:mono} gives $e_{\eta_j}(\omega_j)\ge e_\eta(\omega_j)\ge(1-\eta)\eta^{-1}kT\ln2$, the first inequality because $e_t$ decreases in $t$ and $\eta_j\le\eta$. Therefore
\begin{equation}
I(X;A)\le\sum_j\frac{\hbar\omega_jN_j}{e_{\eta_j}(\omega_j)}\le\frac{\eta\sum_j\hbar\omega_jN_j}{(1-\eta)kT\ln2}\le\frac{\eta\,E_A}{(1-\eta)kT\ln2}.\label{eq:perlink}
\end{equation}
The last step holds because $\sum_j\hbar\omega_jN_j$ is the mean sent energy under $\pi$, which cannot exceed its maximum over inputs. The same bound holds for Bob. Combining it with Eq.~\eqref{eq:split} gives $\mathrm{IL}(f,\varepsilon)-\gamma\le\eta(E_A+E_B)/[(1-\eta)kT\ln2]$, and $\gamma\to0$ gives Eq.~\eqref{eq:general}.
\end{proof}

The bound is independent of the number of modes and of their frequencies. On a noiseless channel, Marwah and Touchette proved a lower bound on the photons of classical optical protocols with Fock-diagonal states that lets photons be traded against the logarithm of the mode count~\cite{MT}, and left open whether protocols reach it. Lemma~\ref{lem:mono} removes that trade, since every frequency pays at least the low-frequency price $(1-\eta)\eta^{-1}kT\ln2$ per bit. Lemmas~\ref{lem:mono} and~\ref{lem:holevo} are the quantum version of the wideband limit of $kT\ln2$ per bit for thermal channels~\cite{Verdu,CD}, here applied to the information that a protocol must leak.

A referee that chooses Alice's measurement after seeing Bob's outcome performs a joint measurement on the two links, which the definition of a classical protocol excludes. The energy step of the proof extends to that case. Conditioning on Bob's outcome leaves a fixed measurement on Alice's system, and Lemma~\ref{lem:holevo} applies to the conditional ensemble, whose mean energy cannot exceed the worst case. Equation~\eqref{eq:AT}, however, is proved only for simultaneous messages, so Corollary~\ref{cor:eq} below does not cover such referees.

Measurement outcomes on bosonic modes need not be discrete, while Eq.~\eqref{eq:AT} is stated for finite alphabets. Lemma~\ref{lem:coarse} closes this gap at an arbitrarily small cost in error.

\begin{lemma}\label{lem:coarse}
For every classical protocol with error $\varepsilon$ and every $\gamma>0$ there is a classical protocol with finite outcome alphabets and error $\varepsilon+\gamma$ whose messages are functions of the original outcomes.
\end{lemma}

\begin{proof}
Let the two measurements have outcomes $a$ and $b$ in measurable spaces $O_A$ and $O_B$, with distributions $P_x$ and $P_y$ for inputs $x$ and $y$. Averaging over the referee's private randomness gives a measurable function $\phi:O_A\times O_B\to[0,1]$, the probability of output one. On the input pair $(x,y)$ the referee outputs one with probability
\begin{equation}
r(x,y)=\iint\phi\,d(P_x\otimes P_y).
\end{equation}
Let $Q=(|U||V|)^{-1}\sum_{x,y}P_x\otimes P_y$. Every $P_x\otimes P_y$ is bounded by $|U||V|\,Q$, so for any measurable $\psi$ with values in $[0,1]$
\begin{equation}
\Big|\iint(\phi-\psi)\,d(P_x\otimes P_y)\Big|\le|U||V|\,\|\phi-\psi\|_{L^1(Q)} .\label{eq:L1}
\end{equation}

Measurable rectangles generate the product $\sigma$-algebra, so simple functions on finite unions of rectangles are dense in $L^1(Q)$. Any finite union of rectangles can be refined to a grid $\{R_i\times S_j\}$, where $\{R_i\}$ is a finite partition of $O_A$ and $\{S_j\}$ a finite partition of $O_B$. We may therefore choose $\psi=\sum_{ij}\psi_{ij}\mathbf 1_{R_i\times S_j}$ with $\|\phi-\psi\|_{L^1(Q)}\le\gamma/(|U||V|)$. Replacing each $\psi_{ij}$ by its nearest point in $[0,1]$ does not increase $|\phi-\psi|$ anywhere, since $\phi$ takes values in $[0,1]$.

In the new protocol Alice sends the index $i$ of the cell $R_i$ that contains $a$, Bob sends the index $j$ of the cell $S_j$ that contains $b$, and the referee outputs one with probability $\psi_{ij}$. The messages are functions of the original outcomes and take finitely many values. By Eq.~\eqref{eq:L1} every output probability changes by at most $\gamma$, so the error is at most $\varepsilon+\gamma$.
\end{proof}

\begin{corollary}\label{cor:eq}
There is a constant $c>0$ such that every classical protocol that computes $\EQ$ with error $\varepsilon<1/6$ over these channels satisfies
\begin{equation}
E_A+E_B\ \ge\ \big[c\sqrt n-O(\log n)\big]\,\frac{1-\eta}{\eta}\,kT\ln2 .\label{eq:CSWY}
\end{equation}
For every $\varepsilon<1/2$ it also satisfies
\begin{equation}
E_A+E_B\ \ge\ F(n,\varepsilon)\,\frac{1-\eta}{\eta}\,kT\ln2 .\label{eq:main}
\end{equation}
\end{corollary}

\begin{proof}
We first prove Eq.~\eqref{eq:CSWY}. Fix $\gamma\in(0,1/6-\varepsilon)$. Lemma~\ref{lem:coarse} turns the protocol into one with finite messages $M_A$ and $M_B$, which are functions of $A$ and $B$, and error at most $\varepsilon+\gamma$. Its referee outputs ``equal'' with some probability $\psi(m_A,m_B)$. We replace it by a deterministic referee that outputs ``equal'' if and only if $\psi>1/2$. Fix an input pair, and let $Z$ be the probability that the randomized referee answers wrongly given the messages. Then $\mathbb EZ\le\varepsilon+\gamma$, and the deterministic referee can answer wrongly only when $Z\ge1/2$. Markov's inequality gives $P(Z\ge1/2)\le2(\varepsilon+\gamma)<1/3$. The messages are unchanged, so the result is a private-coin simultaneous-message protocol with finite messages, a deterministic referee and error below $1/3$, the setting of Ref.~\cite{Chakrabarti2001}. Its informational cost therefore satisfies $I(X;M_A)+I(Y;M_B)\ge\Omega(\sqrt n)-O(\log n)$ for $X$ and $Y$ independent and uniform. Data processing gives $I(X;A)\ge I(X;M_A)$ and $I(Y;B)\ge I(Y;M_B)$. Equation~\eqref{eq:perlink} holds for every input distribution and so for the uniform one, which yields
\begin{equation}
E_A+E_B\ge\frac{(1-\eta)kT\ln2}{\eta}\big[I(X;M_A)+I(Y;M_B)\big].
\end{equation}

We now prove Eq.~\eqref{eq:main}. For every $\gamma>0$, Lemma~\ref{lem:coarse} again gives finite messages with error $\varepsilon+\gamma$. Data processing and Eq.~\eqref{eq:AT} give $\mathrm{IL}(\Pi)\ge\max_\pi I(XY;M_AM_B)\ge F(n,\varepsilon+\gamma)$. It remains to let $\gamma\to0$. Each function inside the supremum in Eq.~\eqref{eq:AT} is continuous in $\varepsilon$, so the supremum $F$ is lower semicontinuous. It is also non-increasing in $\varepsilon$. A larger $\varepsilon$ shrinks the allowed set $\varepsilon'<1/2$ and lowers $g_3(\varepsilon')$, and the bracket in Eq.~\eqref{eq:AT} increases with $g_3$ because $g_3<n$. Lower semicontinuity and monotonicity together give $F(n,\varepsilon+\gamma)\to F(n,\varepsilon)$. Hence $\mathrm{IL}(\EQ,\varepsilon)\ge F(n,\varepsilon)$, and Theorem~\ref{thm:classical} gives Eq.~\eqref{eq:main}.
\end{proof}

Theorem~\ref{thm:classical} turns any lower bound on information leakage into a lower bound on energy. Equation~\eqref{eq:perlink} does the same for the informational cost of Ref.~\cite{Chakrabarti2001}. Through the latter, the argument above gives $E_A+E_B\ge[\Omega(\tilde C(f))-O(\log n)](1-\eta)\eta^{-1}kT\ln2$ for every $f$ on $n$-bit inputs computed with error below $1/6$, a published route with unspecified constants. For any Boolean $f$ on $n_A$ and $n_B$ input bits, Arrazola and Touchette show [Ref.~\cite{AT}, Lemma~7]
\begin{equation}
\mathrm{IL}(f,\varepsilon)\ \ge\ \delta_1\big[\mathrm{CC}_{\rm priv}(f,\varepsilon+\delta_1+\delta_2)-g_2(n_A,n_B,\delta_2)-4\big]-2g_1\big(\mathrm{CC}_{\rm priv}(f,\varepsilon)\big),\label{eq:ILCC}
\end{equation}
where $\mathrm{CC}_{\rm priv}$ is the private-coin simultaneous-message complexity. With Lemma~\ref{lem:coarse} this holds for the protocols here once $\varepsilon$ is replaced by $\varepsilon+\gamma$ with any $\gamma>0$, so the classical energy of a task grows with its private-coin simultaneous-message complexity, up to the factor $\delta_1$ and logarithmic terms. A quantum energy advantage then needs a quantum protocol whose energy grows more slowly, which Theorem~\ref{thm:quantum} supplies for equality.

\subsection{Coherent-state protocol}\label{sec:coherent}

A quantum referee can compare two phase-encoded codewords by interference without reading either one. Equal codewords leave one output port of every beam splitter dark. The referee looks for photons at these ports, and on equal inputs only thermal photons can mislead it. A carrier near $kT\ln n$ makes such photons rare. The proof needs the probability that a displaced thermal state contains no photon. If $\tau_\nu$ is the thermal state with mean photon number $\nu$, then
\begin{equation}
\langle0|D(\beta)\tau_\nu D(\beta)^\dagger|0\rangle=\frac{1}{1+\nu}\exp\!\Big(-\frac{|\beta|^2}{1+\nu}\Big),\label{eq:vac}
\end{equation}
because the left side equals $\pi$ times the Husimi function $Q(\alpha)=\langle\alpha|\tau_\nu|\alpha\rangle/\pi$ of $\tau_\nu$ at $-\beta$~\cite{Husimi1940}.

\begin{theorem}\label{thm:quantum}
Fix $\varepsilon\in(0,1)$ and $\delta\in(0,1/2)$, and let $R(\delta)=1-H_2(\delta)$ with $H_2$ the binary entropy. Take a binary code of length $m=\lceil n/R(\delta)\rceil$ with at least $2^n$ words and relative distance at least $\delta$, which exists by the Gilbert--Varshamov bound~\cite{Gilbert1952,Varshamov1957}. Suppose both links have transmissivity $\eta$ at the carrier frequency $\omega$ defined by
\begin{equation}
\frac{\hbar\omega}{kT}=\ln\!\Big(1+\frac{m(1-\eta)}{\varepsilon}\Big).\label{eq:carrier}
\end{equation}
Then a protocol with coherent states, one beam splitter per mode pair and photon counting computes $\EQ$ with error at most $\varepsilon$ and energy
\begin{equation}
E_A+E_B=\frac{1+\varepsilon/m}{\delta\eta}\,\ln\frac1\varepsilon\,\ln\!\Big(1+\frac{m(1-\eta)}{\varepsilon}\Big)\,kT .\label{eq:Eq}
\end{equation}
\end{theorem}

\begin{proof}
At most $2^{mH_2(\delta)}$ words lie within distance $\delta m$ of a given word. The Gilbert--Varshamov bound therefore gives a binary code of length $m$ and minimum distance at least $\delta m$ with at least $2^{m[1-H_2(\delta)]}$ words. Since $m\ge n/R(\delta)$, these are at least $2^n$ words, enough to encode $x$.

Alice sends $\bigotimes_i|(-1)^{c_i(x)}\alpha\rangle$ and Bob sends $\bigotimes_i|(-1)^{c_i(y)}\alpha\rangle$ on $m$ modes at frequency $\omega$. The thermal attenuator maps $|\alpha\rangle\langle\alpha|$ to $D(\sqrt\eta\alpha)\tau_\nu D(\sqrt\eta\alpha)^\dagger$ with $\nu=(1-\eta)\bar n(\omega)$. A balanced beam splitter maps a pair of displacements $D(\beta_1)\otimes D(\beta_2)$ to $D((\beta_1+\beta_2)/\sqrt2)\otimes D((\beta_1-\beta_2)/\sqrt2)$, and it leaves $\tau_\nu\otimes\tau_\nu$ unchanged because a product of thermal states with equal occupation is invariant under passive linear optics. The dark port of pair $i$ is therefore in the state $D(\beta_i)\tau_\nu D(\beta_i)^\dagger$ with
\begin{equation}
\beta_i=\sqrt{\eta/2}\,\alpha\big[(-1)^{c_i(x)}-(-1)^{c_i(y)}\big].
\end{equation}
This displacement vanishes where the codewords agree and has $|\beta_i|^2=2\eta|\alpha|^2$ where they differ. The referee counts the photons in all dark ports and answers ``equal'' if and only if their total number $K$ is zero. The $m$ dark-port modes are independent, so by Eq.~\eqref{eq:vac}
\begin{equation}
P(K=0)=\prod_{i=1}^m\frac{1}{1+\nu}\exp\!\Big(-\frac{|\beta_i|^2}{1+\nu}\Big).
\end{equation}

For $x=y$ every $\beta_i$ vanishes, and $\ln(1+\nu)\le\nu$ gives
\begin{equation}
P_{x=y}(K\ge1)=1-(1+\nu)^{-m}\le1-e^{-m\nu}\le m\nu .
\end{equation}
For $x\ne y$ the codewords differ in at least $\delta m$ positions. Dropping the factor $(1+\nu)^{-m}\le1$ and writing $\mu=m\eta|\alpha|^2$ for the received photon number per party gives
\begin{equation}
P_{x\ne y}(K=0)\le\exp\!\Big(-\frac{2\delta m\eta|\alpha|^2}{1+\nu}\Big)=\exp\!\Big(-\frac{2\delta\mu}{1+\nu}\Big).\label{eq:errors}
\end{equation}

The carrier~\eqref{eq:carrier} sets $e^{\hbar\omega/kT}-1=m(1-\eta)/\varepsilon$, so $\bar n=\varepsilon/[m(1-\eta)]$ and $\nu=\varepsilon/m$. A false alarm, in which equal inputs are declared unequal, then has probability at most $\varepsilon$. The choice $\mu=(1+\nu)\ln(1/\varepsilon)/(2\delta)$ makes a miss, in which unequal inputs are declared equal, at most as likely. Each party sends $m|\alpha|^2=\mu/\eta$ photons of energy $\hbar\omega$, so
\begin{equation}
E_A+E_B=\frac{2\hbar\omega\,\mu}{\eta}=\frac{(1+\varepsilon/m)\ln(1/\varepsilon)}{\delta\eta}\,\hbar\omega ,
\end{equation}
and inserting the carrier~\eqref{eq:carrier} gives Eq.~\eqref{eq:Eq}.
\end{proof}

Write $E_{\rm cl}$ for the least energy $E_A+E_B$ of a classical protocol for equality with error $\varepsilon$, and $E_{\rm q}$ for the energy of the quantum protocol. Every number given for $E_{\rm cl}$ below is the lower bound~\eqref{eq:main}.

\begin{corollary}\label{cor:ratio}
For every $\eta\in(0,1)$, $T>0$ and $\varepsilon\in(0,1/2)$,
\begin{equation}
\frac{E_{\rm cl}}{E_{\rm q}}\ \ge\ \frac{(1-\eta)\delta\ln2}{1+\varepsilon/m}\,\frac{F(n,\varepsilon)}{\ln(1/\varepsilon)\ln[1+m(1-\eta)/\varepsilon]}=\Omega\!\Big(\frac{\sqrt n}{\ln n}\Big).\label{eq:ratio}
\end{equation}
\end{corollary}

\begin{proof}
Dividing Eq.~\eqref{eq:main} by Eq.~\eqref{eq:Eq} gives the first expression. At fixed $\delta$ and $\varepsilon$ the code length $m$ is proportional to $n$ up to rounding, so $\ln[1+m(1-\eta)/\varepsilon]=\ln n+O(1)$. The bound $F(n,\varepsilon)$ approaches $0.849(1/2-\varepsilon)^2\sqrt n$ for large $n$. The ratio of the two therefore grows as $\sqrt n/\ln n$.
\end{proof}

Equation~(1) of the Letter states both sides with explicit constants at $\varepsilon=0.01$, and each follows from one fixed choice of parameters. Any admissible $\delta_1$ and $\delta_2$ bound the supremum in Eq.~\eqref{eq:AT} from below. At $\delta_1=0.245$ and $\delta_2=1.7\times10^{-5}$ the expression in braces gives $F(10^{10},0.01)\ln2\ge0.1400\times10^5$. With $\delta_1$ and $\delta_2$ held fixed, its leading term $2\delta_1\sqrt{g_3(\varepsilon')}\sqrt n$ grows as $\sqrt n$, while the subtracted terms grow only as $\ln n$. The expression divided by $\sqrt n$ therefore increases beyond $n=10^{10}$, and $F(n,0.01)$ is at least as large. Corollary~\ref{cor:eq} then gives
\begin{equation}
E_{\rm cl}\ \ge\ c_1\sqrt n\,\frac{1-\eta}{\eta}\,kT\label{eq:c1}
\end{equation}
with $c_1=0.14$ for $n\ge10^{10}$. The constant approaches $0.849\,(1/2-\varepsilon)^2\ln2=0.1413$ for large $n$.

Theorem~\ref{thm:quantum} holds for every $\delta$, so the quantum side can also use one fixed value. We take $\delta=0.47$, for which $R(\delta)=2.60\times10^{-3}$. Bounding $1-\eta$ by $1$ in Eq.~\eqref{eq:Eq} and using $n/R\le m\le n/R+1$ gives $E_A+E_B\le c_2(n)\ln n\,kT/\eta$ with
\begin{equation}
c_2(n)=\Big(1+\frac{R\varepsilon}{n}\Big)\frac{\ln(1/\varepsilon)}{\delta}\,\frac{\ln[1+(n/R+1)/\varepsilon]}{\ln n}.\label{eq:c2}
\end{equation}
A ratio $\ln(an+b)/\ln n$ with $an+b>n$ decreases with $n$, and here $a=1/(R\varepsilon)>1$. The first factor also decreases. Hence $c_2(n)\le c_2(10^8)=15.4$ for every $n\ge10^8$ and every $\eta$, which is the constant $c_2=16$ of the Letter. For large $n$ it falls slowly toward $\ln(1/\varepsilon)/\delta=9.8$.

The classical side of this separation is tight up to a constant factor. The price per leaked bit in Lemma~\ref{lem:mono} is the capacity per photon of the thermal-loss channel in the wideband limit, which measurements on individual outputs attain~\cite{Jarzyna2019}, so that step cannot be improved. The leakage bound is tight in its dependence on $n$. The best known classical protocol for equality in this setting sends about $32\sqrt n$ bits, as estimated in Ref.~\cite{Guan2016} for the protocol of Ref.~\cite{Babai1997}, and sending these bits at the wideband capacity per photon costs an energy of order $\sqrt n\,(1-\eta)\eta^{-1}kT$. The least classical energy therefore lies between the bound of Corollary~\ref{cor:eq} and about $160$ times that bound at $\varepsilon=0.01$. A better constant in the information-complexity bound would raise the proven ratio by up to this factor, without any change to the physics.

\subsection{Lower bounds on the quantum energy}\label{sec:qlower}

A lower bound on the quantum energy follows from the same price per bit. The referee must accept Bob's state for $y=x$ and reject it for every other $y$, given Alice's state. Bob's received ensemble must therefore carry a fixed amount of information about $y$, however the senders encode and however the referee measures.

\begin{theorem}\label{thm:qfloor}
Let every mode cross a thermal attenuator as in Sec.~\ref{sec:proofs}\,\ref{sec:class}, with $\eta_j\le\eta<1$. Let the senders share neither randomness nor entanglement with each other or with the referee, and let the referee apply any measurement to the two received systems. Every such protocol that computes $\EQ$ on $\{0,1\}^n$ with error at most $\varepsilon$ on every input pair, with $2\varepsilon+2^{-n}<1$, satisfies
\begin{equation}
E_A+E_B\ \ge\ 2\,d\big(1-\varepsilon\,\big\|\,\varepsilon+2^{-n}\big)\,\frac{1-\eta}{\eta}\,kT\ln2,\label{eq:qfloor}
\end{equation}
where $d(p\|q)=p\log_2(p/q)+(1-p)\log_2[(1-p)/(1-q)]$ is the binary relative entropy.
\end{theorem}

\begin{proof}
Average over each sender's private coins, and write $\rho_x$ and $\sigma_y$ for the states that reach the referee. The coins and the channels of the two senders are independent, so the referee receives $\rho_x\otimes\sigma_y$. Let $A$, with $0\le A\le1$, be the operator for the answer ``equal'', including any private randomness of the referee. For each $x$ define the operator $B_x=\mathrm{tr}_1[(\rho_x\otimes1)A]$ on Bob's received system, which satisfies $0\le B_x\le1$. The number $\mathrm{tr}(B_x\sigma_y)$ is the probability of the answer ``equal'' on inputs $(x,y)$, so that
\begin{subequations}
\begin{align}
\mathrm{tr}(B_x\sigma_x)&\ge1-\varepsilon,\label{eq:Bacc}\\
\mathrm{tr}(B_x\sigma_y)&\le\varepsilon\quad(y\ne x).\label{eq:Brej}
\end{align}
\end{subequations}
Let $Y$ be uniform on $\{0,1\}^n$ and $\bar\sigma=2^{-n}\sum_y\sigma_y$. Since $\mathrm{tr}(B_x\sigma_x)\le1$, averaging Eq.~\eqref{eq:Brej} over $y$ gives $\mathrm{tr}(B_x\bar\sigma)\le\varepsilon+2^{-n}$. The two-outcome measurement $\{B_x,1-B_x\}$ cannot increase the relative entropy, so
\begin{equation}
D(\sigma_x\|\bar\sigma)\ \ge\ d\big(\mathrm{tr}B_x\sigma_x\,\big\|\,\mathrm{tr}B_x\bar\sigma\big)\ \ge\ d\big(1-\varepsilon\,\big\|\,\varepsilon+2^{-n}\big),\label{eq:Dfloor}
\end{equation}
where the second step uses that $d(p\|q)$ increases in $p$ and decreases in $q$ for $p>q$. The Holevo quantity of Bob's received ensemble is the average of $D(\sigma_y\|\bar\sigma)$ over $y$, so it obeys the same bound. The proof of Lemma~\ref{lem:holevo} bounds this Holevo quantity itself, and the chain of Eq.~\eqref{eq:perlink} then gives $E_B\ge d(1-\varepsilon\|\varepsilon+2^{-n})(1-\eta)\eta^{-1}kT\ln2$. The operators $C_y=\mathrm{tr}_2[(1\otimes\sigma_y)A]$ give the same bound for Alice.
\end{proof}

At $\varepsilon=0.01$ the right side of Eq.~\eqref{eq:qfloor} is $9.0\,(1-\eta)\eta^{-1}kT$ for every large $n$. The coherent-state protocol at $n=10^{12}$ and small $\eta$ uses $374\,kT/\eta$, which exceeds this floor by a factor of $41$. The carrier factor $\ln(1+m/\varepsilon)\approx38.5$ accounts for nearly all of it.

Theorem~\ref{thm:qfloor} also limits the best achievable ratio from above. The best known classical protocol sends about $32\sqrt n$ bits, each at the price of Lemma~\ref{lem:mono}, and every quantum protocol pays for at least $2d(1-\varepsilon\|\varepsilon+2^{-n})$ bits at the same price. The least classical energy is therefore at most about $32\sqrt n/[2d(1-\varepsilon\|\varepsilon)]\approx2.5\sqrt n$ times the energy of any quantum protocol at $\varepsilon=0.01$. With Corollary~\ref{cor:ratio}, the best achievable ratio lies between order $\sqrt n/\ln n$ and order $\sqrt n$.

With a shared seed, which the theorem excludes, the classical side reaches an energy of order $kT$ (Sec.~\ref{sec:scope}\,\ref{sec:priv}), and the joint received state is then no longer a product.

Theorem~\ref{thm:qfloor} uses thermal noise only through the price per bit, which is lowest at low frequency, so it gives no reason for a carrier near $kT\ln n$. That reason lies in the test. The coherent-state protocol rejects as soon as a photon appears in any of its rejection ports, so every rejection port must be nearly free of thermal photons. A code for $2^n$ inputs needs many rejection ports, and a link that is quiet in many modes is a link at high frequency. The next theorem turns this argument into a bound for the class of protocols that use coherent states, linear optics and a zero-count test.

The proof splits the rejection ports at a frequency $\zeta kT/\hbar$. The acceptance of equal inputs limits the thermal noise, and therefore the number of ports below that frequency. Those few ports cannot separate $2^n$ inputs. A covering argument with balls of radius $\rho/2$ finds many inputs whose signals nearly agree there. These inputs must then differ in the ports above $\zeta kT/\hbar$ by at least a distance $\Delta$, and each photon there costs at least $\zeta kT$.

\begin{theorem}\label{thm:darkport}
Let both links have transmissivity $\eta$ at every frequency. Let each sender encode each input in a fixed multimode coherent state. Let the referee apply a lossless passive interferometer that mixes only received modes of equal frequency, and answer ``equal'' if a fixed set of output ports, the rejection ports, stays dark. Let $\mu_{\max}$ be the largest number of signal photons, over both senders and all inputs, that one sender delivers to the rejection ports. If such a protocol computes $\EQ$ on $\{0,1\}^n$ with error at most $\varepsilon$, then for every $\rho>0$ with $\Delta>0$,
\begin{equation}
E_A+E_B\ \ge\ \big(1-2^{-n/2}\big)\,\Delta^2\,\zeta\,\frac{kT}{\eta},\label{eq:darkport}
\end{equation}
where $\Gamma=\ln[(1-\varepsilon)/\varepsilon]$, $\varepsilon_0=\ln[1/(1-\varepsilon)]$, $s_e^2=\varepsilon_0e^{\varepsilon_0}$, $\Delta=[\Gamma-(\rho+s_e)^2]^{1/2}-s_e$, and $\zeta$ is defined by
\begin{equation}
\ln\!\Big(1+\frac{1-\eta}{e^\zeta-1}\Big)=\frac{4\varepsilon_0}{n}\log_2\!\Big(1+\frac{4\sqrt{\mu_{\max}}}{\rho}\Big).\label{eq:Xdef}
\end{equation}
\end{theorem}

\begin{proof}
Both links add $\nu(\omega)=(1-\eta)\bar n(\omega)$ thermal photons to every received mode at frequency $\omega$. A passive interferometer maps a product of thermal states with equal occupation onto itself. Each rejection port $k$, at frequency $\omega_k$, therefore carries a thermal state with occupation $\nu_k=\nu(\omega_k)$, displaced by an amplitude $r_k$. The ports are independent. Write $u_x$ and $w_y$ for the port amplitudes produced by Alice's and Bob's signals, so that $r=u_x+w_y$. The probability that all rejection ports stay dark is
\begin{equation}
P_0(r)=Z\exp\Big(-\sum_k\frac{|r_k|^2}{1+\nu_k}\Big),\qquad Z=\prod_k\frac{1}{1+\nu_k}.\label{eq:P0}
\end{equation}

Equal inputs must be accepted. Let $e_x=u_x+w_x$ be the port amplitude for the input pair $(x,x)$. Both factors of $P_0$ are at most one, so the condition $P_0(e_x)\ge1-\varepsilon$ bounds each of them from below by $1-\varepsilon$ and gives
\begin{subequations}
\begin{align}
\sum_k\ln(1+\nu_k)&\le\varepsilon_0,\label{eq:Znoise}\\
\|e_x\|^2&\le\varepsilon_0e^{\varepsilon_0}=s_e^2,\label{eq:esmall}
\end{align}
\end{subequations}
where the second line uses $1+\nu_k\le1/Z\le e^{\varepsilon_0}$. Unequal inputs must be rejected. The condition $P_0(r)\le\varepsilon$ with $Z\ge1-\varepsilon$ gives $\|r\|^2\ge \Gamma$ for every pair $x\ne y$.

Split the ports at a frequency $\hbar\omega=\zeta kT$ into a set $L$ below it and a set $H$ above it. Each port in $L$ has $\ln(1+\nu_k)>\psi(\zeta)\equiv\ln[1+(1-\eta)/(e^\zeta-1)]$, so Eq.~\eqref{eq:Znoise} allows fewer than $\varepsilon_0/\psi(\zeta)$ ports in $L$. The vectors $w_y^L$ lie in a ball of radius $\sqrt{\mu_{\max}}$ in a real space of dimension $2|L|$. That ball is covered by at most $(1+4\sqrt{\mu_{\max}}/\rho)^{2|L|}$ balls of radius $\rho/2$. With $\zeta$ chosen by Eq.~\eqref{eq:Xdef}, this number is at most $2^{n/2}$, so some ball contains a set $S$ of at least $2^{n/2}$ inputs.

Take $y\ne y'$ in $S$ and the input pair $(y',y)$. Its port amplitude is $r=e_{y'}+w_y-w_{y'}$. The part in $L$ obeys $\|r^L\|\le s_e+\rho$, and $\|r\|^2\ge \Gamma$ then gives $\|r^H\|^2\ge \Gamma-(s_e+\rho)^2$. Subtracting $e_{y'}^H$ once more,
\begin{equation}
\|w_y^H-w_{y'}^H\|\ \ge\ \Delta .\label{eq:Hsep}
\end{equation}
For $|S|$ vectors with pairwise distances at least $\Delta$, the identity $\sum_{i<j}\|a_i-a_j\|^2=|S|\sum_i\|a_i\|^2-\|\sum_ia_i\|^2$ gives an average squared norm of at least $(1-1/|S|)\Delta^2/2$. Some $y\in S$ therefore has $\|w_y^H\|^2\ge(1-1/|S|)\Delta^2/2$.

The interferometer is lossless and mixes only modes of equal frequency. The photons that Bob's signal delivers to the ports at frequency $\omega$ therefore number at most $\eta$ times the photons he sends at $\omega$. Every port in $H$ has $\hbar\omega_k\ge \zeta kT$, and hence
\begin{equation}
E_B\ \ge\ \frac{1}{\eta}\sum_{k\in H}\hbar\omega_k|w_{y,k}|^2\ \ge\ \Big(1-\frac1{|S|}\Big)\frac{\Delta^2}{2}\,\zeta\,\frac{kT}{\eta}.\label{eq:EBdark}
\end{equation}
The same argument with Alice's port amplitudes gives the same bound for $E_A$, and $|S|\ge2^{n/2}$ gives Eq.~\eqref{eq:darkport}.
\end{proof}

Theorem~\ref{thm:darkport} reproduces the form of Eq.~\eqref{eq:Eq} once $\mu_{\max}$ is eliminated. The bound depends on $\mu_{\max}$ only through a logarithm inside Eq.~\eqref{eq:Xdef}, and $\mu_{\max}$ is itself limited by the energy. Every rejection port has $\nu_k\le e^{\varepsilon_0}-1$, hence $\hbar\omega_k\ge x_{\min}kT$ with $x_{\min}=\ln[1+(1-\eta)/(e^{\varepsilon_0}-1)]$, so that $\mu_{\max}\le\eta\max(E_A,E_B)/(x_{\min}kT)$.

For large $n$ and fixed $\rho$, and while $\mu_{\max}$ grows at most as a power of $\ln n$, Eq.~\eqref{eq:Xdef} gives $\zeta=\ln[(1-\eta)n/\varepsilon]-O(\ln\ln n)$, while $\Delta^2$ tends to $\Gamma$ as $\rho$ and $\varepsilon$ become small. A faster growth of $\mu_{\max}$ would by itself raise the energy above order $\ln n$. Within this class the energy is therefore at least of order $\ln(1/\varepsilon)\ln(n/\varepsilon)\,kT/\eta$, which is the form of Eq.~\eqref{eq:Eq}.

Table~\ref{tab:darkport} compares the two at $\varepsilon=0.01$, with $\rho$ optimized and $\mu_{\max}$ fixed self-consistently. The protocol of Theorem~\ref{thm:quantum} stays within a factor of about three of the bound, and the factor falls slowly as $n$ grows. Two features of the protocol account for the excess. It uses $\ln(1/\varepsilon)/(2\delta)$ received photons per sender with $\delta<1/2$, and its code length $m$ exceeds $n$ by the factor $1/R(\delta)$ inside the logarithm.

\begin{table}[H]
\centering
\begin{tabular}{@{}rrrrr@{}}
\toprule
$n$ & Eq.~\eqref{eq:qfloor} & Eq.~\eqref{eq:darkport} & Eq.~\eqref{eq:Eq} & ratio\\
\midrule
$10^{8}$ & $9.0$ & $81$ & $284$ & $3.5$\\
$10^{10}$ & $9.0$ & $100$ & $329$ & $3.3$\\
$10^{12}$ & $9.0$ & $119$ & $374$ & $3.1$\\
$10^{16}$ & $9.0$ & $157$ & $463$ & $2.9$\\
$10^{24}$ & $9.0$ & $234$ & $638$ & $2.7$\\
\bottomrule
\end{tabular}
\caption{Lower bounds on the quantum energy, in units of $kT/\eta$, against the energy of the coherent-state protocol at $\varepsilon=0.01$ and small $\eta$. The general bound of Theorem~\ref{thm:qfloor} holds for every protocol that shares neither randomness nor entanglement, and the bound of Theorem~\ref{thm:darkport} for coherent states, linear optics and a zero-count test. The last column is the ratio of the protocol energy to the second bound.}
\label{tab:darkport}
\end{table}

Within this class the ratio $E_{\rm cl}/E_{\rm q}$ is therefore of order $\sqrt n/\ln n$, with the classical side known up to the factor of about $160$ and the quantum side up to about three. The class contains the coherent-state protocol of Theorem~\ref{thm:quantum} and every variant of it with another code, other frequencies or several dark ports. It does not contain the threshold test of Sec.~\ref{sec:numerics}, which tolerates some noise counts, nor protocols with Fock states, squeezing or measurements other than photon counting after an interferometer.

Theorems~\ref{thm:qfloor} and~\ref{thm:darkport} leave open whether a protocol outside this class can avoid the factor $\ln n$. Fingerprints that use fewer modes and more photons per mode are the natural candidates. With fewer modes a protocol would also collect less of the noise floor of Sec.~\ref{sec:floor} and need its phase reference for a shorter time.

\subsection{Single-photon protocol}\label{sec:single}

Theorem~\ref{thm:quantum} requires the two carriers to be phase-locked. Jachura \textit{et al.} proposed a fingerprinting protocol that removes this requirement~\cite{Jachura2017}. It uses single photons and Hong--Ou--Mandel interference, implements the swap test~\cite{HOM1987,GarciaEscartin2013} and is insensitive to the global phase of each photon. We show that on the thermal channel its energy also grows only as $\ln n$, with a stronger dependence on loss, $\eta^{-2}$ in place of $\eta^{-1}$.

The Hong--Ou--Mandel test sees only the magnitude of the overlap of the two photons. That magnitude is small when two codewords differ in about half their positions, and close to one when they nearly agree or nearly disagree. The code must therefore keep every pair of distinct codewords away from both distance $0$ and distance $M$.

\begin{lemma}\label{lem:code}
For $\delta\in(0,1/2)$ and $M\ge(n+3)/[1-H_2(\delta)]$ there is a binary code of $2^n$ words of length $M$ whose pairwise distances all lie in $[\delta M,(1-\delta)M]$.
\end{lemma}

\begin{proof}
Draw $L=2^{n+1}$ words of length $M$ independently and uniformly at random. The distance between two of them is binomial with parameters $M$ and $1/2$. By the Chernoff bound~\cite{Chernoff1952} it falls below $\delta M$ with probability at most $2^{-M[1-H_2(\delta)]}$, and by symmetry it exceeds $(1-\delta)M$ with the same bound. A pair is therefore at a bad distance with probability at most $2\cdot2^{-M[1-H_2(\delta)]}\le2^{-n-2}$, where the last step uses $M[1-H_2(\delta)]\ge n+3$. Two equal words have distance zero and count as a bad pair.

Each word has $L-1$ partners, so its expected number of partners at a bad distance is at most $L\,2^{-n-2}=1/2$. Let $J$ be the number of words that have at least one such partner. Then $J$ is at most the total number of bad partners summed over words, and $\mathbb EJ\le L/2$. Some draw has $J\le L/2$. Removing those $J$ words leaves at least $L/2=2^n$ words, which are distinct and have all pairwise distances in $[\delta M,(1-\delta)M]$.
\end{proof}

The proof for single photons cannot use Eq.~\eqref{eq:vac}, which applies to coherent signals only. We instead treat thermal noise as a small random displacement and bound its effect on every outcome probability. The thermal attenuator equals pure loss followed by a random Gaussian displacement with $\mathbb E|\beta|^2=\nu$ on each mode, as a comparison of the covariance matrices of the two Gaussian channels~\cite{Weedbrook2012} shows. Lemma~\ref{lem:disp} limits the change that such a displacement makes to a signal with few photons.

\begin{lemma}\label{lem:disp}
Let $\rho$ be supported on states with at most $\kappa$ photons in total, and let independent random displacements $D(\beta_j)$ act on its modes with $\sum_j\mathbb E|\beta_j|^2=\Sigma$. Then
\begin{equation}
\tfrac12\big\|\mathbb E_\beta\,D(\beta)\rho D(\beta)^\dagger-\rho\big\|_1\le\sqrt{(4\kappa+2)\,\Sigma}.\label{eq:disp}
\end{equation}
\end{lemma}

\begin{proof}
A state with at most $\kappa$ photons is a mixture of pure states with at most $\kappa$ photons, and the trace distance is jointly convex. It therefore suffices to prove
\begin{equation}
\tfrac12\big\|D(\beta)|\phi\rangle\langle\phi|D(\beta)^\dagger-|\phi\rangle\langle\phi|\big\|_1\le\sqrt{4\kappa+2}\,\|\beta\|\label{eq:fixed}
\end{equation}
for a pure state $|\phi\rangle$ with at most $\kappa$ photons and a fixed $\beta$. Averaging over $\beta$ and using Jensen's inequality, $\mathbb E\|\beta\|\le(\mathbb E\|\beta\|^2)^{1/2}=\sqrt\Sigma$, then gives Eq.~\eqref{eq:disp}.

For $\beta\ne0$ define $b=\sum_j\beta_j^*a_j/\|\beta\|$, a bosonic mode with $[b,b^\dagger]=1$. Since $\sum_j(\beta_ja_j^\dagger-\beta_j^*a_j)=\|\beta\|(b^\dagger-b)$, the displacement is $D(\beta)=e^{-iG}$ with the Hermitian generator $G=i\|\beta\|(b^\dagger-b)$. The mode $b$ is a normalized combination of the $a_j$, so $b^\dagger b$ is bounded by the total photon number. Hence $\langle b^\dagger b\rangle\le \kappa$ and $\langle bb^\dagger\rangle\le \kappa+1$ in $|\phi\rangle$.

The Mandelstam--Tamm bound $|\langle\phi|e^{-iG}|\phi\rangle|\ge\cos\Delta G$ holds for $\Delta G\le\pi/2$~\cite{Mandelstam1945}. It gives $1-|\langle\phi|D(\beta)|\phi\rangle|^2\le\sin^2\Delta G\le(\Delta G)^2$. For $\Delta G>\pi/2$ the same inequality holds trivially, since then $(\Delta G)^2>1$. Expanding the square,
\begin{equation}
(\Delta G)^2\le\langle G^2\rangle=\|\beta\|^2\big\langle2b^\dagger b+1-b^2-b^{\dagger2}\big\rangle .\label{eq:varG}
\end{equation}
The Cauchy--Schwarz inequality gives $|\langle\phi|b^2|\phi\rangle|=|\langle b^\dagger\phi|b\phi\rangle|\le(\langle bb^\dagger\rangle\langle b^\dagger b\rangle)^{1/2}\le\sqrt{\kappa(\kappa+1)}\le \kappa+1/2$, and the same holds for $b^{\dagger2}$. Therefore $\langle G^2\rangle\le(4\kappa+2)\|\beta\|^2$. For pure states the trace distance in Eq.~\eqref{eq:fixed} equals $(1-|\langle\phi|D(\beta)|\phi\rangle|^2)^{1/2}$, which proves Eq.~\eqref{eq:fixed}.
\end{proof}

\begin{theorem}\label{thm:onephoton}
Fix $\delta\in(0,1/2)$, a code from Lemma~\ref{lem:code} of length $M$, $\varepsilon\in(0,1)$ and $N=\lceil\ln(1/\varepsilon)/[2\delta(1-\delta)\eta^2]\rceil$. Suppose both links have transmissivity $\eta$ at the carrier frequency $\omega$ defined by
\begin{equation}
\frac{\hbar\omega}{kT}=\ln\!\Big(1+\frac{2(1-\eta)NM(8N+2)}{\varepsilon^2}\Big).\label{eq:carrier1}
\end{equation}
The protocol of Ref.~\cite{Jachura2017}, read here with ideal threshold detectors in place of the photon-number-resolving detectors of that reference, with $N$ single photons per sender, balanced beam splitters and independent, unknown phases, computes $\EQ$ with error at most $2\varepsilon$ and energy $E_A+E_B=2N\hbar\omega$.
\end{theorem}

\begin{proof}
Alice's $k$th photon is $|\psi_k(x)\rangle=e^{i\theta_k}M^{-1/2}\sum_i(-1)^{c_i(x)}a_{k,i}^\dagger|0\rangle$ over $M$ time bins, with an arbitrary phase $\theta_k$. Bob builds $|\psi_k(y)\rangle$ from $c(y)$ in the same way. The two photons of pair $k$ have overlap
\begin{equation}
|\langle\psi_k(x)|\psi_k(y)\rangle|=\Big|\frac1M\sum_i(-1)^{c_i(x)+c_i(y)}\Big|=|s|,\qquad s=1-\frac{2d(x,y)}{M},
\end{equation}
whatever the phases $\theta_k$. The referee combines the $k$th photons bin by bin on a balanced beam splitter and answers ``equal'' if and only if it records zero coincidences between the two outputs.

We first treat pure loss, under which each photon survives independently with probability $\eta$. If a photon of a pair is lost, at most one photon reaches the beam splitter, so a coincidence is impossible. If both survive, two single photons with overlap $|s|$ give a coincidence with probability $(1-|s|^2)/2$~\cite{HOM1987,GarciaEscartin2013}. For $x=y$ one has $|s|=1$, so the coincidence probability vanishes and the referee always answers correctly. For $x\ne y$, Lemma~\ref{lem:code} gives $d(x,y)\in[\delta M,(1-\delta)M]$ and hence $|s|\le1-2\delta$. Each pair then coincides with probability at least
\begin{equation}
p=\eta^2\,\frac{1-(1-2\delta)^2}{2}=2\delta(1-\delta)\eta^2 .
\end{equation}
The pairs are independent, so all $N$ of them miss with probability at most $(1-p)^N\le e^{-pN}\le\varepsilon$ by the choice of $N$.

The thermal attenuator equals pure loss followed by a random displacement with $\mathbb E|\beta|^2=\nu$ on each mode. After pure loss the state carries at most $\kappa=2N$ photons on the $2NM$ modes, and the displacements have $\Sigma=2NM\nu$. The referee's beam splitters and detectors form a fixed measurement, so Lemma~\ref{lem:disp} bounds the change of every outcome probability by $\sqrt{(8N+2)\,2NM\nu}$. The carrier~\eqref{eq:carrier1} sets $\nu=(1-\eta)/(e^{\hbar\omega/kT}-1)=\varepsilon^2/[2NM(8N+2)]$, so this change is at most $\varepsilon$. The error is then at most $\varepsilon$ for $x=y$ and at most $2\varepsilon$ for $x\ne y$. The two senders emit $2N$ photons of energy $\hbar\omega$ in total.
\end{proof}

The energy grows as $\eta^{-2}kT\ln n$, so the ratio to Eq.~\eqref{eq:main} is again $\Omega(\sqrt n/\ln n)$. At $\eta=0.8$ and total error $0.01$, that is $\varepsilon=0.005$, the optimum over $\delta$ lies near $\delta=0.42$ with $N=17$ photons per sender. With $E_{\rm 1ph}=2N\hbar\omega$, the ratio $E_{\rm cl}/E_{\rm 1ph}$ is then $0.24$, $21$ and $1.4\times10^7$ at $n=10^8$, $10^{12}$ and $10^{24}$, with equal energies near $n=1.8\times10^9$. Over this range the carrier rises from $\hbar\omega=40\,kT$ to $77\,kT$. A numerical evaluation at the carrier~\eqref{eq:carrier1} gives a thermal error near $10^{-7}$ against the budget $\varepsilon=0.005$, so Lemma~\ref{lem:disp} is conservative and the energy is overestimated.

The protocol needs single-photon sources whose photons are indistinguishable in frequency and arrival time. With a Hong--Ou--Mandel visibility $V$, a surviving pair with equal inputs coincides with probability $(1-V)/2$. The false-alarm probability caused by the visibility then stays below $\varepsilon$ for $V\ge1-2\varepsilon/(N\eta^2)$, which is $0.999$ here. Together with thermal noise the error on equal inputs is at most $2\varepsilon$, and on unequal inputs a lower visibility only adds coincidences. Light that is imperfectly matched occupies additional modes. Detecting these modes as well adds thermal noise of the same order, which the margin of the thermal bound covers.

The two sources also need a common clock and a relative frequency stable to about $1/(M\Delta t)$, the inverse duration of a codeword of $M$ bins of length $\Delta t$. Their absolute phases are free. The phase lock of Theorem~\ref{thm:quantum} contains the same frequency condition and also fixes the relative phase. At $n=10^{12}$, $\eta=0.8$ and total error $0.01$ the optimal code has $M\approx5.4\times10^{13}$ bins and the carrier lies near $980$~nm. At a bin rate of 1~GHz the relative frequency must then stay within about $2\times10^{-5}$~Hz, a fractional stability of $6\times10^{-20}$. Frequency bins across a band of $4.4$~THz shorten the codeword to about $12$~s, but the bins are then only $0.08$~Hz apart, and the two sources must agree on frequency well within that spacing. The single-photon protocol thus trades the phase lock for a frequency reference that is at least as demanding.

Coincidence suppression beyond a visibility of one half cannot be explained semiclassically, so this protocol is nonclassical even where the coherent-state protocol admits a semiclassical reading.

\section{Numerical methods}\label{sec:numerics}

The ratios in the Letter divide a maximized leakage bound by a minimized quantum energy. The leakage bound is $F(n,\varepsilon)$ of Eq.~\eqref{eq:AT}. The quantum energy depends on the test that the referee applies, and two tests enter.

\begin{figure}[H]
\centering
\includegraphics[width=0.6\textwidth]{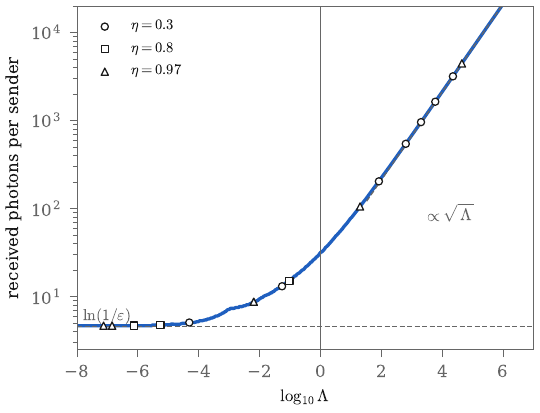}
\caption{Received photons per sender in the coherent-state protocol for error $\varepsilon=0.01$, with the threshold and code distance optimized, against $\Lambda=n(1-\eta)\bar n(\omega)$, the thermal photon number collected over $n$ modes. Points at random $(n,\omega)$ for three transmissivities fall on one curve.}
\label{fig:collapse}
\end{figure}

The zero-count test of Theorem~\ref{thm:quantum} rejects at the first dark-port photon, and its energy has the closed form~\eqref{eq:Eq}. It fails once the expected number of noise counts $m\nu$ exceeds about $\varepsilon$. The threshold test accepts when the dark-port count $K$ is below an integer $k_0$, so it tolerates a few noise photons. The quantum energies quoted in the Letter, Fig.~1(b) of the Letter, Fig.~\ref{fig:collapse} and the noise-floor values of Secs.~\ref{sec:floor} and~\ref{sec:deep} use the threshold test.

For the threshold test we model $K$ as Poisson, with mean $m\nu$ on equal inputs and $m\nu+2\delta\mu$ on unequal inputs at the code distance $\delta$, where $\mu$ is the received photon number per sender. Each mode contributes a thermal count, which is close to Poisson for $\nu\ll1$, the regime of all quoted numbers. For given $n$ and $\nu$ we take the smallest $k_0$ with false-alarm probability at most $\varepsilon$, and then the smallest $\mu$ with miss probability at most $\varepsilon$. We scanned the code distance over 95 values in $[0.02,0.49]$ with Gilbert--Varshamov rate, and the carrier over $\hbar\omega/kT\in[1,140]$ in steps of $0.25$.

We maximized $F(n,\varepsilon)$ over $\delta_1\in\{0.0025,0.005,\dots,0.4975\}$ and $\log_{10}\delta_2\in\{-0.1,-0.2,\dots,-8.9\}$. At $\varepsilon=0.01$ this gives $F/\sqrt n=0.077$, $0.188$, $0.202$ and $0.204$ at $n=10^6$, $10^8$, $10^{10}$ and $10^{12}$. Table~\ref{tab:ratio} combines these values with the energy of the zero-count test, minimized over the same grid of $\delta$. Its entries differ from the Letter in the third digit, because the Letter uses the threshold test.

\begin{table}[H]
\centering
\begin{tabular}{@{}rrrrr@{}}
\toprule
& \multicolumn{2}{c}{$\eta=0.5$} & \multicolumn{2}{c}{$\eta=0.8$}\\
$n$ & $E_{\rm q}/kT$ & $E_{\rm cl}/E_{\rm q}\ \ge$ & $E_{\rm q}/kT$ & $E_{\rm cl}/E_{\rm q}\ \ge$\\
\midrule
$10^{8}$ & 554 & 2.35 & 335 & 0.97\\
$10^{10}$ & 645 & 21.7 & 392 & 8.94\\
$10^{12}$ & 734 & 192 & 448 & 78.8\\
$10^{16}$ & 912 & $1.55\times10^{4}$ & 559 & $6.32\times10^{3}$\\
$10^{24}$ & 1263 & $1.12\times10^{8}$ & 779 & $4.54\times10^{7}$\\
$10^{40}$ & 1958 & $7.22\times10^{15}$ & 1213 & $2.91\times10^{15}$\\
\bottomrule
\end{tabular}
\caption{Energy of the protocol of Theorem~\ref{thm:quantum} and the guaranteed ratio~\eqref{eq:ratio} at $\varepsilon=0.01$.}
\label{tab:ratio}
\end{table}

In the threshold test the required photon number depends on $n$ and $\nu$ only through $\Lambda=n\nu$, up to the rounding of $m=\lceil n/R(\delta)\rceil$. We computed the points in Fig.~\ref{fig:collapse} directly at integer $m$, and they lie on the curve to a relative accuracy of $10^{-8}$.

For $\Lambda\gg1$ a normal approximation gives $\mu\simeq z_{1-\varepsilon}\min_\delta[\delta\sqrt{R(\delta)}]^{-1}\sqrt\Lambda=21.41\sqrt\Lambda$ at $\varepsilon=0.01$, where $z_{1-\varepsilon}=2.33$ is the quantile of the standard normal distribution, and the exact Poisson tail at $\Lambda=10^7$ gives $21.415$. As $\Lambda\to0$ the photon number tends to $\ln(1/\varepsilon)$, the noiseless optimum of a zero-count test. The value $\ln[1/(2\varepsilon)]$ quoted in Ref.~\cite{LJB} comes from the same zero-count test with the error averaged over equally likely equal and unequal inputs, whereas $\varepsilon$ here bounds the error on every input.

A second implementation replaced every grid by an exact search. It obtained the threshold $k_0$ from inverse incomplete gamma functions for the Poisson tails and found the optimal code distance by root finding. It maximized $F$ with Nelder--Mead from 400 starting points. Table~\ref{tab:indep} compares the two implementations. The largest difference is below one percent.

\begin{table}[H]
\centering
\begin{tabular}{@{}lrr@{}}
\toprule
Quantity ($\varepsilon=0.01$) & First & Second\\
\midrule
$E_{\rm cl}/E_{\rm q}$ at $\eta=0.8$, $n=10^8$ & 0.970 & 0.974\\
$E_{\rm cl}/E_{\rm q}$ at $\eta=0.8$, $n=10^{12}$ & 78.9 & 79.0\\
$E_{\rm cl}/E_{\rm q}$ at $\eta=0.8$, $n=10^{24}$ & $4.54\times10^7$ & $4.55\times10^7$\\
$E_{\rm cl}/E_{\rm q}$ at $\eta=0.8$, $n=10^{40}$ & $2.92\times10^{15}$ & $2.92\times10^{15}$\\
coefficient of $\sqrt\Lambda$ & 21.4 & 21.41\\
equal energies, $\eta=0.5$ & $1.95\times10^7$ & $1.95\times10^7$\\
equal energies, $\eta=0.8$ & $1.06\times10^8$ & $1.05\times10^8$\\
largest $\nu_0$ with any advantage & $8.5\times10^{-10}$ & $8.5\times10^{-10}$\\
\bottomrule
\end{tabular}
\caption{Comparison with the second implementation. Both columns use the threshold test, whereas Table~\ref{tab:ratio} uses the zero-count test, so the ratios of the two tables differ slightly in the third digit.}
\label{tab:indep}
\end{table}

The remaining numbers come from the scripts in the code archive~\cite{KamCode}, all built on the first implementation. The single-photon energies and ratios come from \texttt{onephoton.py}, the noise-floor values of Sec.~\ref{sec:floor} from \texttt{model.py}, Fig.~\ref{fig:bs} from \texttt{figS2.py}, Figs.~\ref{fig:space} and~\ref{fig:implant} from \texttt{figS45.py}, Table~\ref{tab:gj} from \texttt{gj.py}, Table~\ref{tab:ref} from \texttt{ref.py}, and the values of Sec.~\ref{sec:deep} from \texttt{deepspace.py}.

\section{Noise floor}\label{sec:floor}

The quantum protocol escapes thermal noise by raising its carrier, which works because the thermal occupation falls with frequency. Detector dark counts and stray light do not fall with frequency, so a background of $\nu_0$ photons per mode remains however high the carrier is, and this background sets the limit of the ratio.

The background does not weaken the classical bound, because Theorem~\ref{thm:classical} already holds without it and extra noise at the receiver can only lower the information that the outcomes carry. In the coherent-state protocol it raises the noise per received mode to $(1-\eta)\bar n(\omega)+\nu_0$, and the zero-count test, which needs $m\nu_0\le\varepsilon$, fails once $n\gtrsim\varepsilon R(\delta)/\nu_0$. Beyond that size the threshold test of Sec.~\ref{sec:numerics} takes over, since it tolerates a few noise counts. Its photon number then grows as $\sqrt{n\nu_0}$, the $\sqrt\Lambda$ branch of Fig.~\ref{fig:collapse}, while the classical bound grows as $\sqrt n$, so the ratio stops growing and saturates.

Table~\ref{tab:floor} lists the saturated ratio at $\eta=0.8$. It scales roughly as $(kT/\hbar\omega)\,\nu_0^{-1/2}$. For $\nu_0>8.5\times10^{-10}$ the ratio stays below one at every $n$.

Dark counts and background light enter this floor differently. Dark counts are a rate $D$, so their contribution per mode is $D/B$, where $B$ is the bandwidth over which the codeword is spread, and it falls as the modes become shorter. Background light has an occupation per mode fixed by its radiance, which bandwidth cannot change.

Present detectors read in nanosecond windows sit just below the threshold. The superconducting detectors of Ref.~\cite{Guan2016} have dark counts of $0.11$~Hz in a $2.5$~ns window, which gives $\nu_0\approx3\times10^{-10}$ and a ratio of $1.6$ at $n=10^{12}$. Spread over a $4.4$~THz band, the same dark counts would contribute only $2.5\times10^{-14}$ per mode. A ratio of $15$ at the same $n$ would require $\nu_0=10^{-12}$.

\begin{table}[H]
\centering
\begin{tabular}{@{}lrrrrr@{}}
\toprule
$\nu_0$ & $10^{-10}$ & $10^{-14}$ & $10^{-18}$ & $10^{-22}$ & $10^{-30}$\\
\midrule
saturated $E_{\rm cl}/E_{\rm q}$ & $2.65$ & $192$ & $1.50\times10^4$ & $1.24\times10^6$ & $9.17\times10^9$\\
\bottomrule
\end{tabular}
\caption{Ratio at saturation ($n=10^{40}$) for a noise floor $\nu_0$ that is constant in frequency, at $\eta=0.8$ and $\varepsilon=0.01$, with the carrier optimized. At $\nu_0=8.5\times10^{-10}$ the ratio rises monotonically with $n$ and levels off within $10^{-3}$ of one.}
\label{tab:floor}
\end{table}

An imperfect interferometer adds a background proportional to the signal. With visibility $V$ the dark port receives about $(1-V)\mu$ photons on equal inputs, which adds at most $(1-V)\mu$ to the false-alarm probability. Running the zero-count test at error $\varepsilon/2$ and requiring $V\ge1-\varepsilon/(2\mu)$ therefore keeps the total error below $\varepsilon$, at the price of raising the energy~\eqref{eq:Eq} by less than a factor $1.2$. At $\varepsilon=0.01$ this requirement is close to $V=0.999$, independent of $n$. The threshold test tolerates a lower visibility, because leaked signal photons count like noise. The threshold and the photon number then rise.

At the dark-count floor $\nu_0=3\times10^{-10}$ of Ref.~\cite{Guan2016} and $\eta=0.8$, the threshold test gives a ratio of $1.56$ at $n=10^{12}$ for $V=1$ and $1.49$ for $V=0.96$, a visibility already reached~\cite{Guan2016}. At $V=0.96$ the quantum energy falls below the classical bound for $n$ above about $4\times10^9$. At this dark-count floor the lower visibility reduces the ratio by less than five percent.

\section{Boson sampling}\label{sec:bs}

The energetic advantage claimed for boson sampling also has a ceiling, but there the ceiling depends on the best known classical algorithm as well as on the hardware. We estimate it below for photon loss and for partial distinguishability. None of the proofs uses this estimate.

Boson sampling has its own notation, in which $n$ is a number of photons, $m$ a number of modes, and $\beta$ the base of the exponential cost of an exact classical sampler.

The energetic advantage claimed for boson sampling~\cite{Soret} compares a photonic sampler with the exact sampler of Clifford and Clifford~\cite{CC2018}, which its authors call one of the fastest known, so its size depends on $\beta$. For $n$ photons in $m=\theta n$ modes the faster sampler of Ref.~\cite{CC2020} costs $\mathrm{poly}(n)\,\beta^n$ with $\beta=\rho(\theta)$ and
\begin{equation}
\rho(\theta)=\frac{(2\theta+1)^{2\theta+1}}{(4\theta)^\theta(\theta+1)^{\theta+1}}.\label{eq:rho}
\end{equation}
Equation~\eqref{eq:rho} gives $\beta=1.688$, $1.808$, $1.953$ and $1.995$ at $\theta=1$, $2$, $10$ and $100$, and $\beta\to2$ as $\theta\to\infty$. A measured implementation gives $\beta=1.78$ at $\theta=1$ and $1.82$ at $\theta=2$~\cite{Senellart}.

Post-selection on events in which all $n$ photons arrive restores the ideal output distribution. The quantum energy per accepted sample then scales as $\eta^{-n}$, which already includes the low acceptance probability $\eta^n$, while the classical cost scales as $\beta^n$, so the energy ratio scales as $(\beta\eta)^n$. It grows exponentially when $\eta>1/\beta$, which is $0.55$ at $\theta=2$ and $1/2$ in the dilute limit, and decays otherwise. Parallel devices restore the sampling rate at a cost in hardware.

Without post-selection the output mixes all numbers $r$ of surviving photons, with $r$ binomial with parameters $n$ and $\eta$, and pricing the classical cost at a factor $\beta$ per surviving photon gives the average
\begin{equation}
\mathbb E\,\beta^r=(1-\eta+\eta\beta)^n .\label{eq:binom}
\end{equation}
We chose this pricing because each surviving photon carries stellar rank one and the cost of strong simulation to a given total-variation error grows exponentially with the total stellar rank~\cite{CW}, although Ref.~\cite{CW} does not treat loss. Because Eq.~\eqref{eq:binom} grows exponentially for every $\eta>0$, the advantage over exact samplers without post-selection grows exponentially at any loss.

For approximate samplers, three recent preprints report classical algorithms that sample lossy boson samplers approximately, for typical Haar-random interferometers, in polynomial time at any constant loss rate~\cite{GJ,Lim,AM}. If these results hold, it follows that the energy advantage without post-selection is bounded by a polynomial in the photon number. The estimate below places the crossover with exact sampling at about $150$ to $630$ input photons, where both samplers cost $10^{21}$ to $10^{148}$ operations, so the cheapest known classical cost remains exponential below those sizes.

The estimate uses the runtime of Ref.~\cite{GJ}. We write $N$ for the number of input photons and $r=\eta N$ for the typical number of survivors, so the runtime is $mrN^3\varepsilon_{\rm s}^{-2}\delta_{\rm s}^{-1}2^{a\ell}$. We take $m=2.1N$ modes and a sampling accuracy $\varepsilon_{\rm s}=0.1$, and we let the guarantee fail on a fraction $\delta_{\rm s}=0.1$ of Haar-random interferometers. The truncation order $\ell$ is the smallest integer with $\eta^{\ell+1}/(1-\eta)\le\varepsilon_{\rm s}^2\delta_{\rm s}$, a condition that Ref.~\cite{GJ} states up to a constant factor, which we set to one. The constant $a$ in the exponent is not given explicitly, so Table~\ref{tab:gj} shows $a=2$, $3$ and $5$. Exact sampling is priced at $\beta^r$ with the measured $\beta=1.82$. For uniform loss Ref.~\cite{GJ} requires $m\ge C_0N^3$, so the entries at $m=2.1N$ extrapolate that result.

\begin{table}[H]
\centering
\begin{tabular}{@{}lrrrr@{}}
\toprule
$\eta$ & $\ell$ & $a=2$ & $a=3$ & $a=5$\\
\midrule
0.54 & 12 & $N=151$, $10^{21}$ & $180$, $10^{25}$ & $235$, $10^{33}$\\
0.60 & 15 & $148$, $10^{23}$ & $179$, $10^{28}$ & $241$, $10^{38}$\\
0.80 & 38 & $180$, $10^{37}$ & $238$, $10^{50}$ & $352$, $10^{73}$\\
0.90 & 87 & $291$, $10^{68}$ & $406$, $10^{95}$ & $634$, $10^{148}$\\
\bottomrule
\end{tabular}
\caption{Number of input photons $N$ at which the polynomial-time sampler of Ref.~\cite{GJ} overtakes exact sampling of the lossy distribution, and the classical operation count there, for three values of the unspecified constant $a$. The sampler is proved for $m\ge C_0N^3$ modes, whereas the table uses $m=2.1N$, so the entries illustrate the trend and do not bound it.}
\label{tab:gj}
\end{table}

Partial distinguishability leads to the same picture through a different algorithm. The best known one truncates the output at order $q$ and costs about $N^{2q}2^qq$ for $N$ input photons~\cite{RenemaPRL2018}, which is polynomial in $N$ at fixed $q$, and it extends to loss~\cite{Renema2018}. We take $q$ as the smallest integer with $(\eta I)^{q+1}/(1-\eta I)\le\varepsilon_{\rm s}^2$. Here $I=x^2$ is the square of the overlap $x$ of two single-photon wave packets, so $\eta I$ is the parameter $\alpha=\eta x^2$ of Ref.~\cite{Renema2018}. Exact sampling is again priced at $\beta^{\eta N}$.

\begin{figure}[H]
\centering
\includegraphics[width=0.6\textwidth]{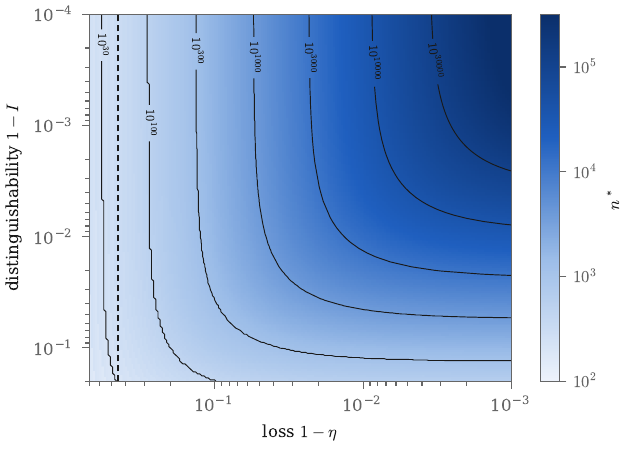}
\caption{Photon number $n^\ast$ at which the truncation algorithm for partial distinguishability becomes cheaper than exact sampling, against loss and distinguishability. Contours give the classical operation count at $n^\ast$. The dashed line is the post-selection threshold $\eta=1/\beta$ with $\beta=1.82$.}
\label{fig:bs}
\end{figure}

Figure~\ref{fig:bs} shows the number of input photons $n^\ast$ beyond which the truncation is cheaper, so that the cheapest known classical cost grows exponentially below $n^\ast$ and polynomially above it. The crossover lies at $n^\ast=262$ with $10^{37}$ operations for $(\eta,I)=(0.54,0.93)$, at $n^\ast=597$ with $10^{124}$ operations for $(0.8,0.95)$, and at $n^\ast=29\,594$ with $10^{7620}$ operations for $(0.99,0.999)$. It rises steeply as $\eta$ and $I$ approach one, but it exists for every imperfect device.

In both tasks the energy advantage grows with size until an imperfection sets a ceiling, which recedes as the imperfection vanishes. For the comparison of two strings the ceiling is set by the hardware through $\eta$, $\nu_0$ and the usable band, and a better classical algorithm cannot lower it because Theorem~\ref{thm:classical} bounds every classical protocol. For sampling the ceiling also depends on the best known algorithm and moves whenever that algorithm improves.

\section{Assumptions}\label{sec:scope}

The separation is a statement about a model, a lossy thermal link between parties that hold private coins, and its reach depends on how closely a physical setting fits that model. The classical bound rests on loss at every usable frequency and on the absence of shared randomness. The quantum energy rests on a band that reaches the carrier and on a phase reference across many modes. The comparison itself counts only the light on the two links.

\subsection{Loss at every usable frequency}

The classical bound turns leaked information into energy through the noise that loss injects. A thermal attenuator mixes each signal mode with the bath, and the admixed occupation $\nu_j=(1-\eta_j)\bar n(\omega_j)$ caps the information that one received photon can carry at $\eta_j\log_2(1+1/\nu_j)$ bits, as Lemma~\ref{lem:holevo} shows. Loss is therefore the physical origin of the price per bit, and the first assumption to examine is that every mode available to the classical side is lossy.

Theorem~\ref{thm:classical} holds only if $\eta_j\le\eta<1$ on all such modes, and this requirement cannot be dropped. In a band with $\eta=1$ the attenuator is the identity channel, so the information per photon is unbounded and the energy per bit $e_t(\omega)$ of Eq.~\eqref{eq:e} tends to zero as $t\to1$. Lossless reversible transport can in principle dissipate arbitrarily little per bit~\cite{Landauer}, so a bound of the present kind cannot hold for it. In practice the binding quantity is the best transmissivity available anywhere in the band that the classical side can reach, which need not be the transmissivity at the quantum carrier.

When the transmissivity depends on frequency, the classical side may choose the most favorable band, and Lemma~\ref{lem:mono} then puts the cost per leaked bit at no less than the infimum of $[1-\eta(\omega)]\eta(\omega)^{-1}kT\ln2$ over the usable frequencies. In free space this favors high frequencies, because diffraction between apertures of diameters $D_t$ and $D_r$ a distance $L$ apart gives $\eta\approx(\pi D_tD_r/4\lambda L)^2$ in the far field, since the beam divergence scales as $\lambda/D_t$~\cite{Kaushal2017}, and this grows as $\omega^2$. If both sides could move from the carrier $\omega$ to a higher frequency $\omega_{\rm e}$ with larger $\eta$, the quantum photons would cost $\hbar\omega_{\rm e}$ rather than $\hbar\omega$. The ratio would then change by the factor $(\omega/\omega_{\rm e})[1-\eta(\omega_{\rm e})]/[1-\eta(\omega)]$, which reduces to $\omega/\omega_{\rm e}$ in the far field, where $\eta\ll1$.

In fiber the dependence is reversed, since standard single-mode fiber is specified to lose at most $0.20$~dB/km at $1550$~nm and $0.35$~dB/km at $1310$~nm~\cite{Corning2025}. At these values the transmissivity over $20$~km is $0.40$ in the first band and $0.20$ in the second. A carrier near $1.3~\mu$m, as needed at $n=10^{12}$ and room temperature, then sees the worse band, while the classical side works near $1550$~nm. Compared with a link of transmissivity $0.20$ at every frequency, the classical bound falls by the factor $0.38$, and the ratio falls with it.

All other numbers in this Supplemental Material refer to links on which both sides work with a common $\eta$. They price the classical bits at the infimum over all frequencies, which favors the classical side. A classical side confined to the band of the carrier pays more per bit, $4.8$ times more at the carrier for $n=10^{12}$ and $\eta=0.8$, and the ratio grows by the same factor.

A real link also has a highest usable frequency $\omega_{\rm max}$, and this caps the ratio. The optimal carrier of Eq.~\eqref{eq:carrier} rises as $kT\ln n$ and therefore reaches $\omega_{\rm max}$ at a finite size. Beyond that size the thermal noise at $\omega_{\rm max}$ acts like the noise floor of Sec.~\ref{sec:floor}, and the ratio saturates, as Fig.~1(b) of the Letter shows for any fixed carrier. For a link confined to $1550$~nm at room temperature, where $\hbar\omega_{\rm max}\approx31\,kT$, the ratio at $\eta=0.8$ is $52$ at $n=10^{12}$ instead of $79$, and it saturates near $2.5\times10^2$, of which it reaches $94$ percent at $n=10^{16}$. If the classical side is held to the same band, its price per bit is $4.75$ times higher, and these ratios grow by that factor. Because the carrier scales with $kT$, a colder link moves this ceiling to larger $n$ at the same wavelength. The growth $\Omega(\sqrt n/\ln n)$ of Corollary~\ref{cor:ratio} thus assumes a band that reaches the carrier of Eq.~\eqref{eq:carrier}, and on a band-limited link the separation is a constant factor set by the band edge.

\subsection{Private randomness}\label{sec:priv}

Communication complexity distinguishes private coins, shared randomness and shared entanglement, and for bounded-error equality in the simultaneous-message model the quantum gap exists only with private coins~\cite{Buhrman2001,Newman1991,KN1997}. Experiments on quantum fingerprinting are framed in the same setting~\cite{Guan2016}. A physical model must therefore not hand shared randomness to the classical side, either as a pre-shared seed or through hardware that the quantum protocol itself requires.

A secret seed of $O(\log n+\log(1/\varepsilon))$ bits, chosen independently of the inputs, would let the senders test equality with $O(\log(1/\varepsilon))$ further bits by Newman's construction~\cite{Newman1991}. The seed selects a hash function known to both senders, and the referee only compares the two hash values. Equation~\eqref{eq:general} then demands an energy of order $(1-\eta)\eta^{-1}kT\ln2\,\log_2(1/\varepsilon)$, about one $kT$ at $\varepsilon=0.01$ and $\eta=0.8$, far below the energies of Theorems~\ref{thm:quantum} and~\ref{thm:onephoton}. Counting the seed does not rescue the bound either. Sent over the same link, its $O(\log n)$ bits together with the $O(\log(1/\varepsilon))$ bits of the test would cost only about $8\,kT$ at $n=10^{12}$ and $\eta=0.8$.

The separation therefore holds only where such a seed cannot be obtained, and we state the adversary model accordingly. The inputs may be chosen by an adversary who sees every public random string before fixing them, while each sender's private coins remain hidden. Parties that meet for the first time are in this situation, because any seed they agree on in public is visible to everyone. So are open networks in which the inputs can be set after any public randomness appears. Inputs chosen after seeing the seed can be made to collide under the selected hash function, which defeats Newman's construction. The model excludes one case that a practical system could use. Public randomness released after the inputs are fixed, such as the output of a randomness beacon that both senders trust, acts as a public coin, and with it the classical side needs only $O(1)$ bits. The separation therefore requires that such a source not reach both senders. The quantum protocols need neither a seed, nor a beacon, nor entanglement between the senders, provided that their phase reference reaches the referee without a common channel to the senders (Sec.~\ref{sec:scope}\,\ref{sec:phase}).

Deployed systems replace the shared seed by a computational assumption and compare large files through a collision-resistant hash function. Shor's algorithm would break elliptic-curve signatures on a large fault-tolerant quantum computer~\cite{Shor1997,ProosZalka2003}, and classical cryptanalysis published collisions for MD5 in 2005 and for SHA-1 in 2017, earlier members of the design family behind SHA-256~\cite{WangYu2005,Stevens2017}. A protocol in which each sender transmits a SHA-256 hash leaks at most $2\times256$ bits, about $355\,(1-\eta)\eta^{-1}kT$ at the price of Lemma~\ref{lem:mono}. This energy is comparable to that of the coherent-state protocol at small $\eta$ and below it at $\eta=0.8$, so the energy separation holds only against protocols that are correct on every input without such an assumption. Theorem~\ref{thm:classical} does not rely on any assumption of this kind.

The phase reference of Theorem~\ref{thm:quantum} could itself hand the senders a shared coin, so we let the classical side use the same lock and check that the bound survives. The lock fixes only the relative phase of the two carriers, while their common phase $\phi$ is random and reaches both links, so the two classical outcomes are correlated through it~\cite{BRS}. A $\phi$ hidden from whoever chooses the inputs would act as a public coin, with which equality needs only $O(1)$ bits~\cite{KN1997}. The reference light is public, however, so the input chooser can learn $\phi$, and we require the error bound to hold for every value of $\phi$. At fixed $\phi$ the two classical outcomes are independent given the inputs, so Eq.~\eqref{eq:split} holds and Corollary~\ref{cor:eq} applies. The coherent-state protocol satisfies the same requirement, because its dark port depends only on the relative phase.

\subsection{Phase reference over many modes}\label{sec:phase}

Of the two quantum protocols, only the coherent-state protocol needs a shared phase, and the cost of that phase does not appear in Eq.~\eqref{eq:Eq}. Three questions decide whether the omission matters, namely how long the phase must hold, how precisely it must be known, and how much light it takes to establish.

The phase must hold across a whole codeword, which is long because the optimal code has a low rate. The energy depends on the code length only through the logarithm in the carrier, while it falls as $1/\delta$ with the code distance. The optimum therefore pushes $\delta$ toward $1/2$ and accepts a long code. At $n=10^{12}$ the optimal distance is $\delta\approx0.474$, so that $R(\delta)\approx0.19\%$ and the codeword has $m\simeq5.2\times10^{14}$ modes, about $520\,n$. At a bin rate of 1~GHz in one spatial mode it lasts about six days. At the crossover near $n=10^8$ the codeword has $m\simeq3\times10^{10}$ modes and lasts about $30$~s.

This duration is not fundamental, since the modes may be any orthogonal modes in time, frequency or space, and a band of width $B$ carries about $B$ modes per second in each spatial mode. A band of $4.4$~THz, the width of the telecom C band, would carry the codeword for $n=10^{12}$ in about two minutes.

The band must then lie at or above the carrier, which for this $n$ is near $1.3~\mu$m at room temperature, because its lower edge has the largest thermal occupation and sets the noise. With the lower edge at the carrier the band spans $0.7\,kT$, which raises the mean photon energy by about one percent. A wide band also requires the relative delay of the two links to be tracked to well below $1/(2\pi B)$, about $40$~fs for this width, so that all frequency bins stay in phase, as across the lines of a frequency comb~\cite{Coddington2009}. Comb-based time transfer already reaches this level over free space, with femtosecond time deviation over $2$~km~\cite{Giorgetta2013} and $113$~km~\cite{Shen2022}, although there the light travels in both directions.

The protocol thus fixes the number of modes, which grows linearly with $n$, and leaves the duration to the available bandwidth. The single-photon protocol has the same freedom, because its photons may occupy $M$ frequency bins instead of time bins, and two-photon interference between frequency bins has been demonstrated~\cite{Lu2018}.

The required precision does not grow with $n$. A residual phase error $\Delta\phi$ lowers the visibility by $1-V\approx\Delta\phi^2/2$ and adds about $\mu\Delta\phi^2/2$ to the false-alarm probability of the zero-count test. We ask that this addition stay below $\varepsilon/2$, which gives $\Delta\phi\le(\varepsilon/\mu)^{1/2}\approx0.045$~rad for the $\mu\approx4.9$ received photons of the zero-count optimum at $n=10^{12}$. Running the test at error $\varepsilon/2$, as in Sec.~\ref{sec:floor}, raises $\mu$ to $5.6$ and tightens this value to $0.042$~rad.

Only the relative phase of the two senders matters. With $N$ detected reference photons from each sender its quantum Fisher information is $2N$, so the shot-noise limit~\cite{GLM2011} gives $\Delta\phi\ge1/\sqrt{2N}$, and a precision of $0.045$~rad takes at least $1/(2\Delta\phi^2)\approx250$ reference photons per sender. A balanced beam splitter biased at quadrature attains this limit when the phase is already known approximately, as it is while the referee tracks it.

The way the phase is shared must also respect the private-coin model of Sec.~\ref{sec:scope}\,\ref{sec:priv}. Two-way time transfer, or a reference laser whose light reaches both senders, gives them a common channel after the inputs are fixed. Such a channel can carry a seed. A common phase fixed before the inputs does not help the classical side, as shown in Sec.~\ref{sec:scope}\,\ref{sec:priv}, but phase noise that reaches both senders after the inputs are fixed is a random string that both can read, like the output of a beacon. The lock must therefore use light that travels only toward the referee. Each sender runs its own stabilized laser, and the referee measures the relative phase and delay of the two signals from their reference light. It then corrects both at its own interferometer.

The relative phase of two independent lasers wanders between corrections. Silicon cavities at $124$~K give lasers at $1.5~\mu$m a fractional frequency instability with a flicker floor of $4\times10^{-17}$~\cite{Matei2017}. Between $1$~Hz and $3$~kHz their frequency noise has a white baseline, with seismic and acoustic peaks on top~\cite{Matei2017}. Reference~\cite{Matei2017} describes the noise of one laser by the spectrum $S_y(f)=h_0+h_{-1}/f+h_{-2}/f^2$ of its fractional frequency, with $h_0=3.6\times10^{-33}$~Hz$^{-1}$, $h_{-1}=2.5\times10^{-33}$ and $h_{-2}=4\times10^{-36}$~Hz. Suppose the referee predicts the frequency difference from the preceding interval, as in a Ramsey measurement. The relative phase of two such lasers at frequency $\nu_{\rm L}$ then acquires in a time $\tau$ the mean square error
\begin{equation}
\langle\Delta\phi^2\rangle=2\,(2\pi\nu_{\rm L})^2\int_0^\infty S_y(f)\,\frac{4\sin^4(\pi f\tau)}{(\pi f)^2}\,df .\label{eq:hold}
\end{equation}
It stays within $0.045$~rad for $\tau\approx0.15$~s.

The number of corrections decides how the reference light grows with $n$. A codeword of $m$ modes in a band $B$ needs $\lceil m/(B\tau)\rceil$ corrections, each costing about $250$ reference photons per sender. While one correction covers the codeword, this cost is fixed and the ratio grows with $n$. For codewords much longer than $B\tau$ modes the cost grows linearly with $n$, whereas the classical bound grows as $\sqrt n$, so the ratio falls. For given hardware the ratio therefore peaks where the codeword outgrows one lock.

For the lasers of Ref.~\cite{Matei2017} and a band of $4.4$~THz, one lock covers $B\tau\approx6.5\times10^{11}$ modes, and the ratio peaks at about $5.2$ near $n=4\times10^{11}$. It is $4.0$ at $n=10^{12}$ and falls below one near $n=3\times10^{13}$. The product $B\tau$ is thus a second hardware number, next to the noise floor of Sec.~\ref{sec:floor}. As it grows, the peak rises and moves to larger $n$ [Fig.~\ref{fig:space}(b)]. At $B\tau=10^{15}$ the ratio peaks at about $100$ near $n=4\times10^{14}$. Both hardware numbers are most favorable in space, where the floor is lowest and the whole optical band is open.

Laboratory test beds may still split one laser between the senders. Such a test checks the energy bound under the rules of the model, in which the senders do not use the common source as a seed. It does not test a deployed link. The single-photon protocol needs only a common frequency, not a common phase, and independent references can supply it without any channel between the senders.

Table~\ref{tab:ref} isolates the cost of a single lock at $\eta=0.8$ without a noise floor. It adds $N_{\rm ref}$ received reference photons per sender at the carrier, for values around the $250$ photons estimated above. A fixed $N_{\rm ref}$ adds a constant to the photon number, which moves the crossover to larger $n$ and leaves the $\Omega(\sqrt n/\ln n)$ growth in place. At $N_{\rm ref}=250$ the ratio at $n=10^{12}$ drops from $79$ to $1.9$, while at $n=10^{24}$ it still approaches $10^6$. When the lock must be renewed within a codeword, Fig.~\ref{fig:space}(b) applies instead. The single-photon protocol avoids this cost entirely, at the price of an energy that scales as $1/\eta^2$, which Sec.~\ref{sec:deep} shows to be decisive on lossy links.

\begin{table}[H]
\centering
\begin{tabular}{@{}rrrr@{}}
\toprule
$N_{\rm ref}$ & crossover $n$ & $E_{\rm cl}/E_{\rm q}$ at $n=10^{12}$ & $E_{\rm cl}/E_{\rm q}$ at $n=10^{24}$\\
\midrule
0 & $1.06\times10^{8}$ & 78.9 & $4.54\times10^{7}$\\
10 & $9.75\times10^{8}$ & 26.4 & $1.48\times10^{7}$\\
50 & $1.22\times10^{10}$ & 7.77 & $4.12\times10^{6}$\\
250 & $2.41\times10^{11}$ & 1.93 & $9.52\times10^{5}$\\
500 & $9.26\times10^{11}$ & 1.04 & $4.96\times10^{5}$\\
\bottomrule
\end{tabular}
\caption{Effect of $N_{\rm ref}$ received reference photons per sender at $\eta=0.8$ and $\varepsilon=0.01$, assuming one lock per codeword.}
\label{tab:ref}
\end{table}

\subsection{Unequal links and excluded costs}\label{sec:excluded}

Theorem~\ref{thm:classical} bounds a sum over two links, and both energies count only the light on those links. These two choices matter when the senders differ from each other, and when the rest of the hardware dominates the energy budget.

Theorem~\ref{thm:quantum} assumes equal transmissivities, but unequal ones $\eta_A\ge\eta_B$ can be compensated by choosing amplitudes with $\sqrt{\eta_A}\,\alpha_A=\sqrt{\eta_B}\,\alpha_B$, provided each sender knows its own link. The received amplitudes then match, the dark port stays empty on equal inputs, and the factor $1/\eta$ in Eq.~\eqref{eq:Eq} becomes $(1/\eta_A+1/\eta_B)/2$. The thermal occupation of a dark port becomes the mean of the values of the two links, which shifts the carrier only logarithmically. The classical bound uses the better link. Compared with two links of transmissivity $\eta_A$, the ratio is therefore multiplied, up to this shift, by $2\eta_B/(\eta_A+\eta_B)$, which is $0.18$ when the second link is ten times worse. A much worse second link thus erodes the advantage, although it does not remove it.

Because Theorem~\ref{thm:classical} bounds the total energy $E_A+E_B$, the separation matters only where both senders are energy-limited. For equality with private coins the product of the two message lengths must be $\Omega(n)$~\cite{GRW2008}, and an asymmetric protocol with $O(\log n)$ bits from one sender and $O(n)$ bits from the other attains this up to a logarithmic factor. The sender of the short message leaks little and needs little energy. A battery-powered sensor that compares its stored data with a copy on a mains-powered server can therefore push the cost onto the server, and it gains nothing from the quantum protocol.

Both energies count only the light that leaves the senders, and both exclude local processing, sources, detectors and stabilization. Local processing grows linearly with $n$ on both sides, since a classical sender must read all $n$ input bits and a sender of the coherent-state protocol sets the phases of $m\approx520\,n$ modes at $n=10^{12}$. The comparison is therefore between signal energies, the quantity that capacity bounds for thermal channels address~\cite{Verdu,CD}. Wall-plug energy depends on the efficiency of sources, modulators and detectors, and Sec.~\ref{sec:deep}\,\ref{sec:budget} estimates it for a deep-space link.

\section{Deep-space links and other settings}\label{sec:deep}

Section~\ref{sec:scope} narrows the separation to links on which both senders are energy-limited and cannot share a seed, the usable band reaches the carrier, and the background stays low. Deep-space optical links come closest to these conditions, and implanted devices and verification without disclosure meet several of them.

\subsection{Spacecraft}

Two spacecraft are both energy-limited and need not share a seed. Transmitted power limits every spacecraft link, and the number of bits per received photon is a figure of merit of deep-space optical links~\cite{Jarzyna2025}, while spacecraft of different operators have never met to agree on a secret seed. A typical task compares a large data set, such as a debris catalog or a ledger snapshot, through a common receiver that acts as referee. The senders then need only light sources, while the beam splitter and the detectors sit at the receiver. Relative motion of the two spacecraft adds a Doppler shift between the carriers, which the lock must track together with the delay of Sec.~\ref{sec:scope}.

\begin{figure}[t]
\centering
\includegraphics[width=0.6\textwidth]{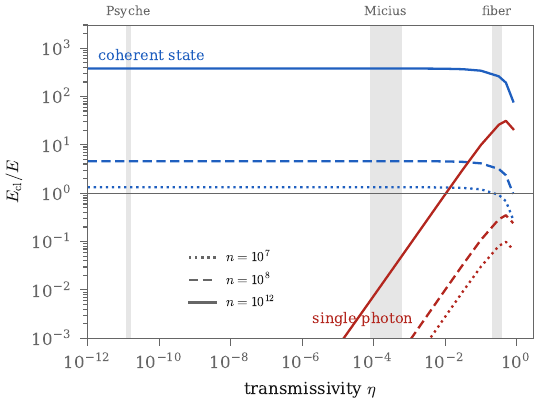}
\caption{Energy ratio against transmissivity for the coherent-state protocol (blue) and the single-photon protocol (red) at $n=10^7$, $10^8$ and $10^{12}$, at error $0.01$ on every input and $\nu_0=0$. Shaded bands mark the transmissivities of a $20$~km telecom fiber, of each Micius downlink, taken as half of the combined loss in decibels~\cite{Yin2017}, and of the Psyche downlink at $1$~au.}
\label{fig:eta}
\end{figure}

Deep-space links also have very small transmissivities, a regime in which the ratio stops depending on $\eta$. For the $22$~cm transmitter of the Psyche demonstration and its $5.1$~m receiver at Palomar~\cite{DSOC}, the diffraction formula of Sec.~\ref{sec:scope} gives $\eta\approx1.4\times10^{-11}$ at $1550$~nm and $1$~au before any other loss. The classical bound carries $(1-\eta)/\eta$ and the coherent-state energy carries $1/\eta$, so $\eta$ enters their ratio only through the factor $1-\eta$ and through the logarithm $\ln[1+m(1-\eta)/\varepsilon]$ in the carrier. At $n=10^{12}$ the factor $1-\eta$ grows by a factor of $5$ from $\eta=0.8$ to $\eta\to0$, while the logarithm grows by four percent, from $36.9$ to $38.5$. The ratio therefore rises from $78.9$ to $378$ and stays there for every $\eta\le10^{-4}$ (Table~\ref{tab:deep} and Fig.~\ref{fig:eta}).

The same factor of five lowers the crossover. At $\eta=10^{-3}$ the two energies are equal near $n=6\times10^6$, against $1.06\times10^8$ at $\eta=0.8$, and the ratio reaches $4.6$ at $n=10^8$. The single-photon protocol fares worse, because both photons of a pair must arrive, which gives its energy a factor $1/\eta^2$ and makes its ratio fall in proportion to $\eta$. At $n=10^{12}$ it drops below one already at $\eta=10^{-2}$. The coherent-state protocol is therefore the one suited to interplanetary links, and the phase reference of Sec.~\ref{sec:scope} is the price of using it there.

\begin{table}[H]
\centering
\begin{tabular}{@{}lrrr@{}}
\toprule
$\eta$ & $E_{\rm cl}/E_{\rm q}$ & $E_{\rm cl}/E_{\rm 1ph}$ & largest $\nu_0$ with an advantage\\
\midrule
$0.8$ & $78.9$ & $21.2$ & $8.5\times10^{-10}$\\
$10^{-2}$ & $374$ & $0.95$ & $2.4\times10^{-8}$\\
$10^{-4}$ & $378$ & $7.5\times10^{-3}$ & $2.5\times10^{-8}$\\
$10^{-11}$ & $378$ & $4.3\times10^{-10}$ & $2.5\times10^{-8}$\\
\bottomrule
\end{tabular}
\caption{Energy ratios of the coherent-state and single-photon protocols at $n=10^{12}$ and error $0.01$ on every input without a noise floor, and the noise floor above which the coherent-state protocol has no advantage at any $n$.}
\label{tab:deep}
\end{table}

Photon-level links with spacecraft already operate in this regime. The Micius satellite sent entangled photon pairs down two links to ground stations $1203$~km apart with a combined loss of $64$ to $82$~dB~\cite{Yin2017}. Split evenly, this is a transmissivity between about $8\times10^{-5}$ and $6\times10^{-4}$ per link, where the coherent-state ratio is within one percent of its limit. The comparison would run in the reverse direction, with two senders and one receiver, but the loss budget is of the same kind.

Background light is the real obstacle, and on the Psyche downlink the present night background would erase the advantage. For the ground receiver of the same mission at the $2.3$~m Aristarchos telescope, Jarzyna \textit{et al.}\ estimate $1.4\times10^4$ background photons per second at night, with about $2000$ temporal modes in each $8$~ns slot behind a $2$~nm filter~\cite{Jarzyna2025}. A receiver that detects only the signal mode then sees $5.6\times10^{-8}$ photons per mode, which is $2.2$ times the largest floor that still allows an advantage, and the best ratio over $n$ is $0.70$. That tolerable floor is already about $30$ times higher than at $\eta=0.8$. The saturated ratio of Sec.~\ref{sec:floor} carries the factor $1-\eta$ of the classical bound and scales as $\nu_0^{-1/2}$, so the threshold scales roughly as $(1-\eta)^2$.

A receiver that already detects a single mode cannot lower the background per mode by filtering, because that background is set by the radiance of the sky in the field of view. A ground station looks through the atmosphere, whose airglow and scattered light dominate this radiance. Above the atmosphere the dominant diffuse background in the near infrared is zodiacal light, sunlight scattered by interplanetary dust. At high ecliptic latitude its intensity at $1.5~\mu$m is a few hundred nW\,m$^{-2}$\,sr$^{-1}$~\cite{Kelsall1998}. An intensity $\lambda I_\lambda=300$~nW\,m$^{-2}$\,sr$^{-1}$ corresponds to an occupation of $c^2I_\nu/(2h\nu^3)\approx1.3\times10^{-14}$ photons per mode and polarization, six orders of magnitude below the night background of the Psyche ground station. Toward the ecliptic plane it is a few times larger.

\begin{figure}[t]
\centering
\includegraphics[width=0.98\textwidth]{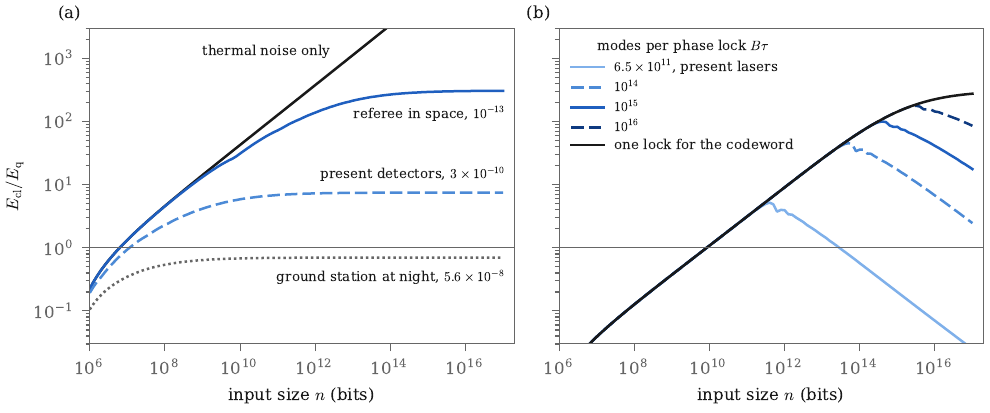}
\caption{Ratio of the classical bound to the energy of the coherent-state protocol on a deep-space link, at $\eta=10^{-4}$ and $\varepsilon=0.01$. The thin horizontal line marks equal energies. (a) Reference light left out, for four noise floors in photons per mode: thermal noise alone, the floor of $10^{-13}$ assumed for a referee in space, the dark counts of the detectors of Ref.~\cite{Guan2016}, and the night background of the Psyche ground receiver~\cite{Jarzyna2025}, where the ratio stays below $0.70$. (b) Floor of $10^{-13}$ with $250$ reference photons per sender for each phase lock. A codeword of $m$ modes needs $\lceil m/(B\tau)\rceil$ locks, where one lock covers $B\tau$ modes. The lowest curve corresponds to the lasers of Ref.~\cite{Matei2017} over a band of $4.4$~THz, and the top curve to a single lock for every codeword. The small steps after each peak come from the integer number of locks. The code distance and the carrier are optimized at every point.}
\label{fig:space}
\end{figure}

A referee placed in space therefore changes the verdict. Take a floor of $10^{-13}$ per mode, which also covers dark counts spread over a terahertz band. At $\eta=10^{-4}$ and $n=10^{12}$ the coherent-state ratio is then $139$, or $21$~dB of link margin, without reference light, and $9.0$ with one phase correction. Figure~\ref{fig:space} shows how the ratio depends on the noise floor and on the number of modes that one lock covers.

The independent lasers that Sec.~\ref{sec:scope}\,\ref{sec:phase} requires limit how far one correction reaches. With the lasers of Ref.~\cite{Matei2017} and a band of $4.4$~THz the ratio peaks at about $5.2$, or $7$~dB, near $n=4\times10^{11}$. A wider band or more stable lasers carry the peak to larger $n$, and with $10^{15}$ modes per lock it reaches about $100$ near $n=4\times10^{14}$. In daylight Ref.~\cite{Jarzyna2025} assumes a ground background about $30$~dB higher than at night, which rules the test out on the ground but does not concern a receiver in space. On deep-space links the size of the gap is thus decided by hardware that Theorem~\ref{thm:classical} leaves open, namely where the referee sits, how wide its detection band is, and how long the two links stay coherent.

\subsection{Energy of the whole link}\label{sec:budget}

Theorem~\ref{thm:classical} counts the energy carried by the signals. A real terminal also spends electrical energy on the source, on the modulator that writes the codeword, on the phase reference, and on pointing and electronics. The two protocols differ in how these costs grow with $n$. At the noise floor used below and for $n$ between $10^{10}$ and $10^{12}$, the coherent-state protocol writes between $1.3n$ and $8n$ modes per sender, while the best known classical protocol sends about $32\sqrt n$ bits in all, as estimated in Ref.~\cite{Guan2016} for the protocol of Ref.~\cite{Babai1997}. A cost paid per mode, or per second of codeword, therefore grows as $n$ on the quantum side and as $\sqrt n$ on the classical side. We ask how small these costs must be for the saving in signal energy to survive, and we compare the answer with a present deep-space link and with present modulators.

We count four items. Both terminals emit their light with the same wall-plug efficiency $w$. Writing one mode of the quantum codeword costs an electrical energy $e_{\rm mod}$. Equipment that runs only for the quantum protocol, such as a narrow-linewidth source and its phase reference, draws a power $P$ per sender. It runs for the duration $m/B$ of a codeword of $m$ modes sent at $B$ symbols per second. Local processing of the data is left out on both sides, as in Sec.~\ref{sec:scope}\,\ref{sec:excluded}. The quantum protocol then uses less electrical energy when
\begin{equation}
\frac{E_{\rm q}}{w}+2m\,e_{\rm mod}+\frac{2mP}{B}<\frac{E_{\rm c}}{w},\label{eq:budget}
\end{equation}
where $E_{\rm c}$ is the signal energy of the classical protocol used for comparison. Two choices of $E_{\rm c}$ bracket the answer. The bound of Theorem~\ref{thm:classical} holds for every classical protocol and every future classical receiver. A present link instead sends the $32\sqrt n$ bits at its measured energy per bit.

The Deep Space Optical Communications experiment on the Psyche spacecraft supplies the present link. Its flight terminal emits $4$~W on average at $1550$~nm through a $22$~cm aperture and has an electrical power allocation of $61$~W, so that $w\approx0.066$~\cite{DSOC}. The link was designed for $2$ bits per received photon~\cite{DSOC}. It carried up to $8.3$~Mb/s at $2.6$~au~\cite{NASA2024}. At the larger distance each bit costs $0.48~\mu$J of light and $7.3~\mu$J of electrical energy. The price per bit of Theorem~\ref{thm:classical} corresponds to $\hbar\omega/[(1-\eta)kT\ln2]\approx45$ bits per received photon at $1550$~nm and $300$~K. A link at its design efficiency therefore pays $22$ times the price per bit, which fixes $\eta\approx1.3\times10^{-13}$ at $2.6$~au. For larger distances we scale the data rate as the inverse square of the distance, as for a fixed terminal whose link is limited by received photons, starting from the $240$ million miles, or $2.58$~au, given in Ref.~\cite{NASA2024}.

\begin{table}[H]
\centering
\begin{tabular}{@{}rrrrrrrr@{}}
\toprule
& & \multicolumn{2}{c}{classical energy} & \multicolumn{2}{c}{largest $e_{\rm mod}$} & \multicolumn{2}{c}{largest $P$}\\
\cmidrule(lr){3-4}\cmidrule(lr){5-6}\cmidrule(l){7-8}
distance & $n$ & present & bound & present & bound & present & bound\\
\midrule
$2.6$~au & $10^{10}$ & $24$~J & $6.7$~mJ & $160$~pJ & $3.4$~fJ & $710$~W & $11$~mW\\
& $10^{12}$ & $235$~J & $67$~mJ & $92$~pJ & $20$~fJ & $400$~W & $82$~mW\\
$5.2$~au & $10^{10}$ & $96$~J & $27$~mJ & $660$~pJ & $14$~fJ & $2.9$~kW & $57$~mW\\
& $10^{12}$ & $955$~J & $0.27$~J & $370$~pJ & $80$~fJ & $1.6$~kW & $0.35$~W\\
$30$~au & $10^{10}$ & $3.2$~kJ & $0.90$~J & $22$~nJ & $0.46$~pJ & $96$~kW & $2.0$~W\\
& $10^{12}$ & $32$~kJ & $9.1$~J & $12$~nJ & $2.6$~pJ & $55$~kW & $12$~W\\
\bottomrule
\end{tabular}
\caption{Electrical energy of the classical comparison and the largest costs that keep the quantum protocol cheaper, from Eq.~\eqref{eq:budget}. ``Present'' sends $32\sqrt n$ bits at the measured energy per bit of the DSOC link, scaled from $2.58$~au, and ``bound'' is the bound of Theorem~\ref{thm:classical} at the same transmissivity. The quantum referee is in space with a floor of $10^{-13}$ per mode, and each sender spends $250$ reference photons per phase correction. The largest $e_{\rm mod}$ assumes $P=0$. The largest $P$ is per sender and assumes $e_{\rm mod}=1$~fJ and $B=4.4\times10^{12}$ symbols per second. The optimal codeword has $7.3n$ modes per sender at $n=10^{10}$, which one phase correction of Sec.~\ref{sec:scope}\,\ref{sec:phase} covers, and $1.3n$ at $n=10^{12}$, which needs two. Here $\varepsilon=0.01$ and $w=0.066$.}
\label{tab:budget}
\end{table}

Table~\ref{tab:budget} lists the thresholds for a referee in space with a floor of $10^{-13}$ per mode and $250$ reference photons per sender for each phase correction. The referee is assumed to have the same transmissivity as the DSOC link, which needs a collecting aperture comparable to the $5$~m telescope of the ground station.

Three effects shorten the optimal codeword at $n=10^{12}$. The noise in every mode reduces it from about $520n$ to $10n$ modes per sender. The reference photons of one phase correction reduce it to $7.6n$. The limited span of a lock reduces it to $1.3n$, which two locks of Sec.~\ref{sec:scope}\,\ref{sec:phase} cover at $4.4\times10^{12}$ symbols per second.

At $n=10^{12}$ and $2.6$~au the present link allows the quantum protocol $92$~pJ per mode, or $400$~W per sender for the equipment that only this protocol uses. The bound allows less by more than three orders of magnitude (Table~\ref{tab:budget}). The thresholds grow as the square of the distance, because the classical cost per bit grows that way and the costs per mode do not.

Present modulators meet the thresholds per mode, even against the bound. A silicon microdisk modulator has switched at $0.9$~fJ per bit at $25$~Gb/s~\cite{Timurdogan2014}, and a photovoltaic silicon modulator has reached $20$~zJ per bit at $1$~Mb/s~\cite{deCea2021}. A symbol rate of $4.4\times10^{12}$ per second needs parallel channels, such as an array of microrings on separate wavelengths, one of which carries $1$~Tb/s on five channels~\cite{Yuan2024}. The channels must then share one phase reference, which the lines of a frequency comb provide.

The binding cost is the one paid per second. At $4.4\times10^{12}$ symbols per second a codeword for $n=10^{12}$ lasts $0.29$~s, while the present link sends the $32\sqrt n$ classical bits in $4$~s at $2.6$~au. Against the present link, the $57$~W that the DSOC terminal is allocated beyond its optical output fits within the $400$~W allowed at $2.6$~au, but it exceeds the allowance set by the bound.

A dedicated terminal is unnecessary. The quantum signal reaches the referee as about $35$ to $130$ photons per sender plus the reference light, so it can share the terminal with ordinary data on a separate wavelength. Pointing and electronics are then paid for by the data traffic, and only the source, the modulator and the phase reference count against the protocol. The data channel must then leak less than $10^{-13}$ photons per mode into the quantum channel, which needs strong isolation between the two wavelengths.

Against the present link this leaves hundreds of watts near $2.6$~au and tens of kilowatts near $30$~au, enough for a stabilized laser and a comb. Against the bound it leaves ten to eighty milliwatts near $2.6$~au, which a dedicated laser and comb exceed, and two to twelve watts near $30$~au. Near the Earth these sources must then already run for another purpose, such as navigation or timekeeping.

Encoding adds one more condition. The codes of Theorem~\ref{thm:quantum} reach the Gilbert--Varshamov rate, which explicit codes are not known to reach. Explicit codes whose encoders run in time linear in the length exist~\cite{Spielman1996}. Their rate is lower at the same distance, so the codeword grows by a constant factor and the costs per mode and per second grow with it. The classical protocol also encodes its input, as a subspace~\cite{Babai1997} or as a codeword of an error-correcting code~\cite{Ambainis1996,GRW2008}, and we treat the cost of computing the codeword as common to both sides.

The modulator cost vanishes when the data already reside in a passive optical element. Quantum-secure authentication of a scattering key illuminates the key with fewer photons than spatial modes and checks the shape of the returned light~\cite{Goorden2014}. Illumination with fewer photons than modes is the regime of the coherent-state protocol. Comparing two fabricated copies of a passive optical element at different sites would be a test of equality, provided that any two distinct elements differ in a constant fraction of their modes. At small $\eta$ the crossover lies near $n=6\times10^6$, so each element would have to hold more than about $10^7$ independent bits.

On a deep-space link the separation therefore saves electrical energy only if the referee sits in space, where the floor can be near $10^{-13}$. The quantum signal must also share a terminal that already runs, and its phase reference must hold over the codeword. The equipment used only by the protocol must stay within Table~\ref{tab:budget}. Each comparison saves the energy that the terminal spends while it sends $32\sqrt n$ bits. On the DSOC terminal at $n=10^{12}$ this transmission takes $4$~s at $2.6$~au and about $9$~min at $30$~au. The separation thus pays off where links are this slow or where comparisons are frequent.

\subsection{Implanted devices}

Implanted sensors are energy-limited in the same way as spacecraft, on a millimeter scale. Optical wireless integrated circuits about $100~\mu$m across are already powered by light and report their data with light, and about $10^4$ of them fit on a square inch of wafer~\cite{Cortese2020}. A swarm of such devices, each storing very little energy, that must confirm identical data, for example after a firmware update, would use an external reader as referee. Devices provisioned together could carry a common seed and fall outside the model. The comparison applies between devices that were never provisioned together, such as sensors from different vendors or implanted at different times.

The optical data favor the coherent-state protocol over the single-photon one. At $1300$~nm, skin of Fitzpatrick types III--IV has an absorption coefficient of $0.091$~mm$^{-1}$ and a reduced scattering coefficient of $1.11$~mm$^{-1}$, and the estimate $\exp[-(\mu_a+\mu_s')l]$ gives $9.8\%$ of the light across the $1.93$~mm of epidermis and dermis~\cite{Setchfield2024}. Interference at the reader needs the two signals in one common mode, while scattering spreads them over many modes, so the transmissivity that enters the protocol lies far below this estimate. Such a transmissivity lies in the flat part of Fig.~\ref{fig:eta}, where the coherent-state ratio has stopped depending on $\eta$ and the single-photon ratio is negligible. Light at $1300$~nm, in the near-infrared window of tissue~\cite{Smith2009}, has $\hbar\omega\approx36\,kT$ at body temperature, which reaches the optimal carrier of Eq.~\eqref{eq:carrier} up to about $n=10^{11}$.

The background inside the body differs from that of a deep-space link. At the carrier the only light emitted by the tissue is its thermal radiation at $310$~K, which the carrier already suppresses, and a reader pressed against the skin excludes ambient light. The noise floor is then set by the dark counts of the detectors, the case of Sec.~\ref{sec:floor}. In the small-$\eta$ regime present superconducting detectors leave a ratio of $7.3$ at $n=10^{12}$, or $4.5$ after $250$ reference photons per sender.

\begin{figure}[t]
\centering
\includegraphics[width=0.58\textwidth]{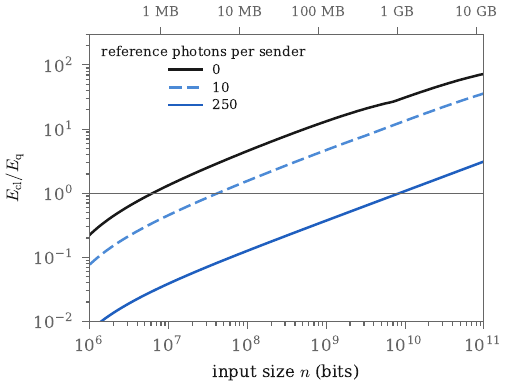}
\caption{Ratio of the classical bound to the energy of the coherent-state protocol against the size of the data, for implanted devices at $\eta=10^{-6}$, a floor of $10^{-13}$ photons per mode and $\varepsilon=0.01$. The curves differ in the number of received reference photons per sender, with one phase lock per comparison. The thin horizontal line marks equal energies, reached at $n=6\times10^6$, $4\times10^7$ and $9\times10^9$. At the floor of present detectors, $3\times10^{-10}$, these sizes become $1.1\times10^7$, $6\times10^7$ and $1.0\times10^{10}$. The upper axis gives the data size in bytes.}
\label{fig:implant}
\end{figure}

Coherence is the main obstacle inside the body. The two signals must reach one common mode at the reader with matched amplitudes and a stable relative phase for the whole codeword. Tissue scatters each signal into a speckle pattern that changes as blood flows and the tissue moves. Through a $1.5$~mm dorsal skin flap of a living mouse the speckle decorrelates within $50$~ms to $2.5$~s, depending on how well the skin is immobilized~\cite{Jang2015}. The phase reference must therefore be renewed at least on this time scale, and a comparison needs at least one phase correction. Its cost is what the protocol cannot afford at small sizes. At $\eta=10^{-6}$ and a floor of $10^{-13}$ per mode, the ratio at $n=10^8$ is $4.5$ without reference light, $1.6$ with $10$ reference photons per sender and $0.13$ with the $250$ that a precision of $0.045$~rad takes. With $250$ reference photons the ratio reaches one only near $n=10^{10}$, more than a gigabyte of data (Fig.~\ref{fig:implant}). The comparison inside the body therefore needs guided optics, for example waveguides that carry the two signals to an implanted referee, where the modes are fixed and the lock can last.

With guided optics and a lock whose light is not counted, the dotted and dashed curves of Fig.~\ref{fig:eta} fix the useful data sizes. At small $\eta$ the two energies are equal near $n=6\times10^6$, so a data string of one megabyte, $8\times10^6$ bits, sits just above the crossover with a ratio of about $1.2$. A string of $12.5$~megabytes, $n=10^8$, reaches a ratio of $4.6$, and the ratio keeps growing as $\sqrt n/\ln n$ until the band edge or the dark counts stop it.

The test certifies that the two transmitted strings are equal, which is less than certifying the firmware each device runs. A compromised device that knows the correct image can transmit it while running something else. Binding the test to the running memory requires a hardware root of trust that measures the memory, as in the trusted platform module~\cite{TPM2015}, and that also drives the modulator directly. With such hardware the test certifies that the trusted readers saw identical images, and the energy advantage applies to that certificate.

\subsection{Information revealed to the referee}

The referee in these settings is often a third party, such as a ground station run by another operator or a reader supplied by a vendor, and it need not be trusted with the data. The bound of Theorem~\ref{thm:classical} speaks to this concern, because the quantity it bounds is the information that the referee's outcomes carry about the inputs.

\begin{figure}[H]
\centering
\includegraphics[width=0.6\textwidth]{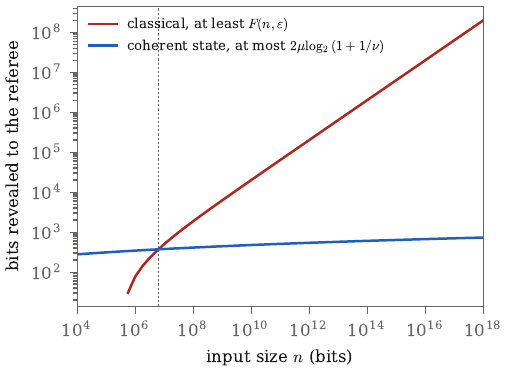}
\caption{Bits revealed to the referee in the comparison of two $n$-bit strings at $\varepsilon=0.01$. The classical curve is the lower bound $F(n,\varepsilon)$ of Eq.~\eqref{eq:AT}, and the quantum curve is the upper bound $2\mu\log_2(1+m/\varepsilon)$ for the zero-count protocol of Theorem~\ref{thm:quantum}. The dotted line marks the crossing near $n=6.3\times10^6$.}
\label{fig:leak}
\end{figure}

Every classical protocol for equality reveals at least $F(n,\varepsilon)$ bits to the referee for some input distribution, whatever algorithm the senders use. The coherent-state protocol reveals at most $2\mu\log_2(1+1/\nu)$ bits for every input distribution. The bound follows from the proof of Lemma~\ref{lem:holevo} applied to the $2m$ received modes with mean occupation $\mu/m+\nu$, since that proof does not use the product form of the measurement. With $\nu=\varepsilon/m$ the quantum bound grows only as $\log n$, while the classical bound grows as $\sqrt n$. At $n=10^{12}$ they are $539$ and $2.0\times10^5$ bits, and Fig.~\ref{fig:leak} shows that the two cross at $n=6.3\times10^6$. Arrazola and Touchette identified this separation in leaked information~\cite{AT}, and the coherent-state protocol attains it on a thermal channel without a computational assumption.

The crossing coincides with the energy crossover at small $\eta$, because both protocols then pay the same price $kT\ln2/\eta$ for each bit revealed to the referee. As $\eta\to0$ the carrier of Eq.~\eqref{eq:carrier} tends to $\hbar\omega=kT\ln(1+m/\varepsilon)$, so the energy of Eq.~\eqref{eq:Eq} becomes $2\mu\ln(1+m/\varepsilon)\,kT/\eta$. This energy is $kT\ln2/\eta$ times the quantum bound on the revealed bits. The classical bound~\eqref{eq:general} charges the same $kT\ln2/\eta$ for each revealed bit in this limit. The energy ratio then equals the ratio of revealed bits, $378$ at $n=10^{12}$ in both Fig.~\ref{fig:eta} and Fig.~\ref{fig:leak}, and the energy advantage is entirely an advantage in what the referee learns.

Reference light is independent of the inputs, so the phase lock of Sec.~\ref{sec:scope}\,\ref{sec:phase} adds nothing to the bits revealed. The leakage separation therefore keeps growing with $n$ when the senders use independent lasers, whereas the energy separation peaks where the codeword outgrows one lock [Fig.~\ref{fig:space}(b)]. A noise floor still lengthens the codeword and raises the photon number, and Table~\ref{tab:leakfloor} gives the ratio of revealed bits at three floors. The quantum bound there uses the thermal occupation alone, because a referee with quieter detectors than those assumed would not see the dark counts. With the detectors of Ref.~\cite{Guan2016} the referee learns $5.9$ to $7.5$ times less than any classical protocol must reveal, and at a floor of $10^{-13}$ the factor reaches $139$ at $n=10^{12}$.

\begin{table}[H]
\centering
\begin{tabular}{@{}rrrr@{}}
\toprule
$\nu_0$ & $n=10^{10}$ & $n=10^{12}$ & $n=10^{14}$\\
\midrule
$3\times10^{-10}$ & $5.9$ & $7.3$ & $7.5$\\
$10^{-11}$ & $16$ & $31$ & $35$\\
$10^{-13}$ & $31$ & $139$ & $268$\\
\bottomrule
\end{tabular}
\caption{Ratio of the classical lower bound $F(n,\varepsilon)$ on the bits revealed to the referee to the quantum upper bound $2\mu\log_2(1+1/\nu)$, at small $\eta$ and $\varepsilon=0.01$. The floor $\nu_0$ enters the decision of the referee, and $\nu$ is the thermal occupation at the optimal carrier.}
\label{tab:leakfloor}
\end{table}

Guan \textit{et al.}\ observed a related separation in the laboratory~\cite{Guan2016}. They sent quantum fingerprints over $20$~km of telecom fiber for input sizes up to $2$~Gbits. The information they transmitted fell below the proven lower bound on the length of classical messages by up to a factor of $1.84$. Their experiment measured transmitted information rather than energy, at detectors and carriers chosen for that purpose. The identity above shows why the two separations go together on lossy links once the carrier suppresses thermal noise.

The verification of nuclear warheads has a related structure, since an inspector must confirm that an item is a genuine warhead without learning its design, and existing proposals use physical zero-knowledge protocols for that reason~\cite{Glaser2014}. The templates there are physical objects. The protocol here applies only after the item and the template have been measured into data strings. That measurement must be trusted in the same way as the firmware above, so the protocol can complement such physical protocols but not replace them.